\documentclass[draft,showpacs,preprintnumbers,amsmath,amssymb]{revtex4-2}
\usepackage[final]{graphicx} 
\usepackage{amssymb}
\usepackage{amsmath}
\newcommand{\dv}{\nabla\!\cdot\!}
\newtheorem{theorem}{Theorem}
\usepackage[T1]{fontenc}
\usepackage{lmodern}    
\usepackage{microtype}  
\begin{document}

\title{Kerr-Newman-Bertotti-Robinson black holes with a free scalar and corresponding Brans-Dicke black holes}

\author{\"Ozg\"ur Delice}
\email{ozgur.delice@marmara.edu.tr}
\affiliation{Physics Department, Marmara University, Faculty of Science, 34722  \. Istanbul, T\" urkiye}

\date{December 17, 2026}

\begin{abstract}
The Kerr-Newman-Bertotti-Robinson (KNBR) black hole, a type $D$ solution of Einstein-Maxwell field equations describing a stationary, rotating, charged black hole immersed in an external Bertotti-Robinson (BR) electromagnetic field, is generalized to include a free scalar field in general relativity (GR). Several families of exact solutions are presented. Although some of them are singular on the horizon or axis, there are solutions with regular horizons that describe a KNBR black hole in external scalar fields, whose only singularities, apart from the seed's ring, are exterior scalar sources or lie at infinity. The properties of these solutions are discussed in detail to explore effects of the scalar field on their algebraic type and singularity properties, on their rod structure, on the electromagnetic field and on geodesic motion. We also present the corresponding solutions in Brans-Dicke (BD) theory, and show that the black holes of GR remain black holes in BD theory. Most of their properties are those of the seed, but in the Jordan frame, unlike Einstein frame, the horizon geometry is distorted by the scalar field. The two theories also differ in the  motion of massive particles, where in BD theory their orbits, including the innermost stable circular orbit (ISCO), are modified, whereas in GR they are those of the seed.  
\end{abstract}
\maketitle

\section{Introduction}

Scalar fields play a central role in GR and in its modifications. In GR a scalar field is  an additional matter field, which enlarges the space of solutions, and provides a testing ground for the properties of the theory, such as no hair theorems. In scalar-tensor theories, the scalar field is part of the gravitational interaction itself. In both cases, exact solutions with nontrivial scalar fields are needed,  and since the field  equations are nonlinear, solution generating techniques are an important complement to solving them directly.

 There are numerous solution generating techniques in theories of gravity, and among these we focus on the ones generating scalar solutions from a GR seed. The first of those techniques, Buchdahl's method \cite{Buchdahl:1959nk} maps a static  Ricci flat vacuum solution of GR to a static solution of the Einstein-scalar theory, i.e. GR with a free scalar, by exploiting the symmetries of the metric  instead of solving the coupled nonlinear equations. When applied to the Schwarzschild metric, it gives the Janis-Newman-Winicour solution \cite{Janis:1968zz}, discovered earlier by Fisher \cite{Fisher:1948yn}, usually  called FJNW solution, the general static, spherically symmetric, asymptotically flat solution, which describes a naked singularity for a nontrivial scalar field. Buchdahl's method is restricted to static vacuum seeds. Janis, Robinson and Winicour \cite{Janis:1969ivo} generalized Buchdahl's method to generate static electrovacuum-scalar solutions from static vacuum seed and confirmed the first static spherical charged scalar solution, first discovered by Penney \cite{Penney:1969xk} via direct integration. Penney \cite{Penney:1968zz} solved the static axisymmetric Einstein-scalar equations, showing that the scalar field obeys the flat-space Laplace equation, so that a large class of solutions exists, with the Janis-Newman-Winicour solution as its spherical limit. McIntosh \cite{McIntosh}, working in the Einstein frame of BD theory, generalized this into a generating technique for stationary axisymmetric  vacuum spacetimes with a free scalar, and Eriş and Gürses \cite{Eris:1976xj} extended it to electrovacuum, generating Einstein-Maxwell-scalar solutions from Einstein-Maxwell seeds by  decoupling the scalar field satisfying a Laplace equation from the equations using the canonical form of the axially symmetric metric in Papapetrou form. Sen and Banerjee \cite{Sen:1998ftn} later formulated it for a general harmonic metric function. 

Brans-Dicke theory is a scalar-tensor theory introduced by Brans and Dicke \cite{Brans:1961sx}, where the gravitational interaction is represented both by a spacetime metric and a scalar field which replaces the Newton constant. Although the role of the scalar field is fundamentally different, BD theory in Einstein frame and GR with a free scalar are equivalent in vacuum or for a conformally invariant source such as the Maxwell field. BD theory in Jordan frame, however, is conformally related to them \cite{Dicke:1961gz}. Therefore, any Einstein-scalar solutions without any additional matter source or conformal matter generated in GR, by for example Buchdahl method, are also solutions of BD theory in Einstein frame or by a conformal transformation in Jordan frame. This chain can be used to generate solutions of BD theory from GR or vice versa. In particular, the static vacuum Brans solutions \cite{Brans:1962zz} are conformally related with JNW solutions, or stationary solutions of McIntosh in Einstein frame BD theory are also solutions of GR. One can also stay in the BD theory without exploiting conformal transformation to obtain static or stationary solutions. That fact is used to generate vacuum solutions by Tiwari and Nayak \cite{Tiwari:1976vc} and also later generalized to electrovacuum solutions from an Einstein-Maxwell seed by Singh and Rai \cite{Singh:1979va} (TNSR method). This method proposes a power law relation between BD scalar and harmonic metric function in terms of the BD parameter $\omega$. Since the Brans solutions have two independent parameters, TNSR method is generalized to have two independent parameters by Kirezli and Delice \cite{Kirezli:2015wda}, and used to present Kerr-Newman-Taub-NUT, magnetized Kerr-Newman and Kinnersley type solutions and later Weyl type static BD solutions \cite{Kirezli:2016nji}. In \cite{Kirezli:2015wda} the authors also showed that the field equations reduce to an Ernst system, and using an Einstein-Maxwell seed, that Ernst system is automatically satisfied, where the scalar field must satisfy Laplace equation and remaining metric function  to be found by quadratures. In this general form, the method becomes equivalent to Eriş-Gürses method in Einstein frame or Einstein-scalar theory, though the authors focused on power law ansatz  to generate solutions, since they are immediate, which makes the axis singular  and the solutions cannot have a regular horizon for $\omega>-3/2$. Note that there are other works  alternative to or generalizing these methods \cite{Chauvineau:2018zjy,Bogush:2020lkp,Barrientos:2026kdl,Canfora:2026wfi}. These include Kaluza-Klein type methods to generate mostly Einstein-Maxwell-dilaton
type solutions \cite{Galtsov:1995mb,Clement:1997tx,Yazadjiev:2013qna}. 

Most of the generated solutions do not describe black holes or even regular horizons. The no-hair theorems for a minimally coupled scalar field \cite{Chase:1970omy,Bekenstein:1971hc,Bekenstein:1972ny}, and Hawking's theorem for BD theory \cite{Hawking:1972qk}, state that a stationary asymptotically flat black hole with a scalar field that is regular on and outside the horizon has a constant scalar field, and is therefore a GR black hole. Hawking's theorem is generalized to general scalar-tensor theories in \cite{Sotiriou:2011dz}. Hence,  the FJNW and Brans solutions are singular on the would-be horizon, and the solutions generated by TNSR method and its extensions are singular on the axis for $\omega>-3/2$. A well known exception is the black hole of Bocharova, Bronnikov, Melnikov and Bekenstein \cite{Bocharova:1970skc,Bekenstein:1974sf,Bekenstein:1975ts}, whose scalar field  is conformally rather than minimally coupled and diverges on the horizon.  A review of hairy black hole solutions evading these theorems  is given in \cite{HerdeiroRaduReview}. A regular horizon solution with a nontrivial scalar field requires  giving up one of the assumptions of these theorems: stationarity of spacetime,  invariance of the scalar field under symmetries of the metric, asymptotic flatness or regularity of the scalar field everywhere outside the horizon. Examples are  the Kerr solution with a uniform scalar gradient found by McIntosh \cite{McIntosh} and its Kerr-Newman generalization in GR and BD theory by  Sen and Banerjee  \cite{Sen:1998ftn}, whose scalar fields diverge at infinity; Schwarzschild black holes in scalar fields growing away from the horizon, interpreted as generated by external matter carrying scalar charge, were constructed by Estevez-Delgado and Zannias \cite{EstevezDelgadoZannias},  and their analogues in scalar-tensor theory were discussed by Park \cite{Park2016}; Schwarzschild  black holes in scalar multipolar universes \cite{Cardoso:2024yrb,Herdeiro:2024oxn}, and their rotating generalizations  \cite{Stelea:2025ppj,Barrientos:2025abs}, with scalar modes growing at infinity; the Kerr  black holes with scalar hair of Herdeiro-Radu \cite{Herdeiro:2014goa} whose complex scalar depends on time and  on the azimuthal angle and is therefore not invariant under the symmetries of the metric; and cosmological black holes with a time dependent scalar field  \cite{Husain:1994uj,Jacobson:1999vr}. Also, for some negative values of BD parameter, $\omega$, there are static \cite{Campanelli:1993sm},  and rotating, charged black holes  \cite{Kim:1998hc,park,Kim:2004pxa} of TNSR type or its extensions \cite{Kirezli:2015wda}, which  have regular horizons with zero temperature for $\omega<-3/2$.

Recently, a class of  algebraically type D solutions of Einstein-Maxwell equations with non aligned electromagnetic field was found \cite{Ovcharenko:2025cpm}, whose particular cases include  Kerr    \cite{Podolsky:2025tle} or Schwarzschild \cite{Alekseev:1996fq,Astorino:2026nhd}  black holes   in a Bertotti-Robinson (BR) \cite{Bertotti:1959pf,Robinson:1959ev}
  universe. Later it was shown that the Kerr-BR solution  of \cite{Podolsky:2025tle} carries a particular electric charge, and the genuine uncharged Kerr-BR  black hole was identified, together with the general Kerr-Newman black hole immersed in a BR electromagnetic field (KNBR)  \cite{Ovcharenko:2026tos}.  These black holes have several advantages over  the earlier magnetized black holes \cite{Ernst:1976mzr,Ernst:1976bsr} 
in the Bonnor-Melvin universe  \cite{Bonnor:1954tis,Melvin:1963qx}. The latter are Petrov type I \cite{Bose:1981wx}, their ergoregions extend to infinity \cite{Gibbons:2013yq}, and although their magnetic field decays away from the axis, test particles  cannot escape to infinity, and their motion can be chaotic \cite{Karas}. The KNBR black holes, in contrast, are of type D, their ergoregions are bounded, their external field is asymptotically uniform, and their metric functions are simple.  These properties make them attractive for studying their mathematical structure and physical properties,  such as their symmetries and global structure \cite{Gray:2025lwy,Ovcharenko:2026pow,Ovcharenko:2026ooh,Zhou:2026xrc}, thermodynamics \cite{Hu:2026slp,Kubiznak:2026uro,Zhang:2026sgj,Yan:2026ocf,Idrissov:2026vrp},  test particle motion \cite{Wang:2025vsx,Zeng:2025tji,Wang:2025bjf,Ali:2025beh,Vachher:2025jsq,Zhang:2025ole,Li:2025rtf,Wang:2026czl,Rehman:2026rzq,Mustafa:2026gly,Xamidov:2026kqs,Wan:2026lca,Kutlu:2026zqu,Wang:2026fdj}, Meissner effect \cite{Siahaan:2026tuf}, energy extraction \cite{Zeng:2025olq,Mirkhaydarov:2026fyn}, other properties \cite{Siahaan:2025ngu,Hu:2026abi}, and also as  seeds for further extensions. Several such extensions have already appeared: by demagnetising  Schwarzschild-BR \cite{Astorino:2026okd},  both Kerr-BR solutions  \cite{Ma:2026otg,Ma:2026gdn}, or accelerating Schwarzschild-BR solution \cite{Barrientos:2026shy}  new Ricci-flat deformations of them  were obtained; accelerating  \cite{Ovcharenko:2026byw} or  Bonnor-Melvin type magnetized \cite{Astorino:2025lih,Astorino:2026nhd} versions were constructed,  and particular solutions were embedded  in  Einstein-Maxwell-Dilaton theories \cite{Ma:2026rro,Hong:2026hsa}, and other theories \cite{Ovcharenko:2026rvj} and configurations \cite{Ahmed:2025ril}. Here we consider a different extension, the addition of a free scalar field in GR and corresponding BD solutions.

In this paper we generalize KNBR solutions to have free massless scalar fields. In other words, we find solutions of Einstein-Maxwell-scalar theory using Eriş-Gürses solution generating technique from KNBR seed solution. There are various solutions \cite{Kim:2004pxa,Astorino:2013xc,Kirezli:2015wda} in which black holes with a scalar field are embedded in a  Bonnor-Melvin magnetic field. However, to our knowledge, all solutions presented here are new for nonvanishing BR magnetic field, except BR magnetic universe itself \cite{Kirezli:2016nji}  and Schwarzschild-BR seed \cite{Barrientos:2026kdl}, both with a line source scalar and singular on the axis. When it vanishes, several of them reduce to known solutions with Kerr-Newman seed or its subcases,  Kerr, Reissner-Nordström or Schwarzschild  seed: The line sources to those obtained  in the works \cite{Tiwari:1976vc,Singh:1979va,Kirezli:2015wda}; the horizon rod and the uniform gradient to those of McIntosh  and of Sen and Banerjee, the Schwarzschild limit of the  latter having been rediscovered in \cite{Cardoso:2024yrb}; the growing multipoles on Schwarzschild to \cite{EstevezDelgadoZannias};  and the multipolar solutions without cross terms to those of  \cite{Herdeiro:2024oxn,Stelea:2025ppj,Barrientos:2025abs}.  
The obtained solutions share the symmetries of the spacetime, namely they are stationary and axially symmetric. The solutions can be grouped into two by their separability structure and multiplicative separable type solutions also can be split according to their coordinate type.  The properties of the solutions are  compared with the seed solution  to see how the scalar field changes them. We also test their singularity structure and classify if any of them  have regular horizons and correspond to black holes in an external scalar universe. Note that scalar clouds \cite{Xu:2026ags} and superradiance \cite{Huang:2026qzj} on KBR were studied  for test scalar fields, whereas here the scalar field is exact and backreacts on the geometry. In the second part of the paper we obtain corresponding solutions for BD theory and discuss similar properties.

The paper is organized as follows. In section II the general Einstein-Maxwell-scalar field equations and Eriş-Gürses technique are given. In section III the Einstein-Maxwell-scalar version of KNBR solution is presented and its scalar field configurations are presented. In section IV, the properties of KNBR-scalar solutions will be discussed regarding their singularity structure, the candidates of being black holes, parameters that change or remain the same, how electromagnetic field is modified, and test particle motion  to determine the effect of the scalar field on those phenomena. Section V is devoted to BD theory, and the solutions are presented and their properties, the distortion due to scalar field on the horizon or ergoregions  and  test particle motion  are discussed in detail. The paper ends with a brief discussion. 

\section{Stationary axisymmetric solutions of Einstein-Maxwell-scalar theory \label{GR} }

In general relativity, the Einstein-Hilbert action in the presence of a free minimally coupled scalar field and a Maxwell field  is given by
\begin{equation}\label{actionEH}
    S _{GR} = \int  \frac{1}{2\kappa}R \sqrt{\left| g \right|} d ^{4} x  +\int \mathcal{L}_{m} \left[\varphi,F, g \right] \sqrt{\left|g \right|} d ^{4} x,
\end{equation}
where the matter Lagrangian, which includes the scalar and Maxwell fields, represented by $\varphi$ and $F$, has the form
\begin{equation}
 \mathcal{L}_m=- \frac{1}{\kappa}  \nabla^\mu \varphi \nabla _{\mu} \varphi -\frac{1}{2\kappa}F_{\mu\nu}F^{\mu\nu}.    
\end{equation} 
The corresponding field equations become
\begin{eqnarray}\label{G}
&& G_{\mu\nu}=\kappa \left(T^\varphi_{\mu\nu}+T^F_{\mu\nu}\right),
\\   
&& \Box\, \varphi=0,\label{BoxES}\\
&& \nabla_\mu F^{\mu\nu}=0, \label{Maxwell}
\end{eqnarray}
for a Maxwell field satisfying $F=d\mathcal A$, where the  Einstein tensor $ G_{\mu\nu}$ is derived from the metric $  g$  and  $T^\varphi_{\mu\nu}$ and $T^F_{\mu\nu}$ denote the energy-momentum tensors of the free scalar and Maxwell field, respectively, given by 
\begin{eqnarray}
&&  T_{\mu\nu}^\varphi=\frac{2}{\kappa}\left(  \nabla_{\mu}\varphi   \nabla_{\nu}\varphi-\frac{1}{2}  g_{\mu\nu}  \nabla^\lambda \varphi  \nabla_\lambda \varphi\right),\\
&& T_{\mu\nu}^F=\frac{2}{\kappa}\left( F^\alpha_{\phantom{\alpha}\mu} F_{\alpha \nu}-\frac{1}{4}  g_{\mu\nu}F^{\alpha\beta}F_{\alpha \beta}\right).  \label{TFmunu}
\end{eqnarray} 
Our aim is to construct new exact solutions of the field equations  (\ref{G},\ref{BoxES},\ref{Maxwell}) that describe Kerr-Newman-Bertotti-Robinson type  solutions in the presence of a scalar field. Since KNBR solution is stationary and axially symmetric, let us start with a general line element with that property in cylindrical coordinates as
\begin{eqnarray}\label{Stationarymetric}
    ds^2=-e^{2U}\left(dt+A\, d \phi \right)^2+ e^{2(K-U)}\left(d\rho^2+dz^2 \right)+ e^{-2U}W^2 d \phi^2,
\end{eqnarray}
where the metric functions are functions of $\rho$ and $z$, namely, $K=K(\rho,z),\,U=U(\rho,z), W=W(\rho,z), A=A(\rho,z).$ Here and below, $\Delta$ and $\nabla$ in equations involving $\rho,z$ only denote the flat two-dimensional operators. Note that, in Einstein-Maxwell theory, the metric function $W$ is harmonic, i. e., $\Delta{W}=0$, with respect to flat two dimensional Laplacian in $\rho,z$, so the canonical choice, $W=\rho$, is mostly used, which brings the line element into the Weyl-Papapetrou form. We, however, will generally leave $W$ free, throughout the paper. Rotations about the axis $W=0$, and time translations are generated by the Killing vectors, $\partial_{ \phi}$  and  $\partial_t$. 

We also consider a Maxwell field respecting the symmetries of the spacetime with the potential one form given as
\begin{equation}\label{vecpot}
 \mathcal{ A}=A_{0}(\rho,z)\,dt+A_3(\rho,z)\,d \phi.  
\end{equation}
where the corresponding  Faraday two form can be calculated from $F=d\mathcal{A}$.  We assume the scalar field $\varphi$ is also a function of $\rho$ and $z$ only.

\subsection{Generating Stationary Einstein-Maxwell-scalar solutions: Eriş-Gürses Method}

There  are many methods generating  scalar solutions from a given GR seed solution, such as Buchdahl's method and its generalizations. For Einstein-Maxwell solutions there is an old method generating solutions of  Einstein-Maxwell-Scalar (EMS) theory by Eriş and Gürses using decoupling of the scalar field to  reduce the field equations into Einstein-Maxwell (EM) field equations with some extra supplementary equations. Hence if the extra equations are also fulfilled, an exact solution of EMS theory is obtained by using a known EM seed solution. 
The following theorem summarizes the general scheme of this method.

\begin{theorem}\label{TheoremGR}
Let (\ref{Stationarymetric}) and  (\ref{vecpot}) describe a (seed) solution  of the Einstein-Maxwell field equations (equations (\ref{G}) with $  T_{\mu\nu}^{\varphi}=0$, and (\ref{Maxwell}), with nonconstant $W$), then the same metric  and field functions with  $K\rightarrow K+\mathcal{K}$ satisfy corresponding Einstein-Maxwell-scalar field equations, provided that the scalar field satisfies 
\begin{equation}\label{scalarGRgen}
  \dv\left(W\nabla\varphi\right)=0,
\end{equation}
 and the auxiliary function $\mathcal{K}$ is determined by quadratures, given by 
\begin{equation}\label{quadGRgen}
  W_{,\rho}\mathcal K_{,\rho}-W_{,z}\mathcal K_{,z}=W\big(\varphi_{,\rho}^2-\varphi_{,z}^2\big),\qquad
  W_{,z}\mathcal K_{,\rho}+W_{,\rho}\mathcal K_{,z}=2W\varphi_{,\rho}\varphi_{,z},
\end{equation}
whose integrability is guaranteed by (\ref{scalarGRgen}) and $\Delta W=0$. The line element of the corresponding EMS theory reads
\begin{equation}\label{GRsolmetric}
  d  s^2=-e^{2U}\left(dt+A\,d \phi\right)^2+e^{2\mathcal K}e^{2(K-U)}\left(d\rho^2+dz^2\right)+e^{-2U}W^2d \phi^2.
\end{equation}
\end{theorem}
In the following, we use this theorem to obtain corresponding EMS solutions for Kerr-Newman-Bertotti-Robinson spacetime describing a charged and rotating black hole surrounded by an asymptotically homogeneous magnetic field. We have summarized main points of this method above. Its derivation  is given in \cite{Eris:1976xj,Sen:1998ftn}. In Section \ref{EGmethodBJBD}  we  re-derive it from the Jordan frame BD equations presented in the Appendix by a conformal transformation.

\section{Kerr-Newman-Bertotti-Robinson solutions with a free scalar}

\subsection{Review of Kerr-Newman-Bertotti-Robinson  black hole \label{KNBRreview}}
Recently a solution of Einstein-Maxwell equations corresponding to a Kerr-Newman black hole embedded in an external, nonaligned, homogeneous electromagnetic field was presented \cite{Ovcharenko:2026tos,Podolsky:2025tle}. Due to some attractive features of this solution such as being of type $D$ and having an asymptotically homogeneous electromagnetic field, it has attracted considerable interest.
 The line element of this solution is:
\begin{eqnarray}\label{KNBR}
&&ds^2=\frac{1}{\Omega^2}\left\{-\frac{Q}{\Sigma}\left(dt-a\sin^2\theta\,d \phi\right)^2+\Sigma\, \left(\frac{dr^2}{Q}+\frac{d\theta^2}{P} \right) 
+\frac{P}{\Sigma}\sin^2\theta\left[a\,dt-(r^2+a^2)\,d \phi\right]^2\right\},
\end{eqnarray}
 and $t,r,\theta, \phi$ are the usual Boyer-Lindquist coordinates with  the following metric functions
\begin{eqnarray}\label{metricfunctons}
&&\Sigma=r^2+a^2\cos^2\theta,\ P=1+B^2\mu^2\cos^2\theta,\ Q=I\Delta, \\   && \Omega^2=I-B^2\Delta\cos^2\theta, \
I=(1+kBr)^2+B^2r^2,\nonumber \\ 
&& \Delta=(1+k^2)a^2-2mr+(1+k^2-e^2/a^2)r^2, \nonumber
\end{eqnarray}
and the constants
\begin{eqnarray}\label{constants}
&&k=\frac{es-amB}{a(1+e^2B^2)},\quad s^2=1+(e^2-a^2)B^2-(m^2+e^2)a^2B^4,\quad \\
&&\mu^2=m^2-(1+k^2)^2a^2+(1+k^2)e^2. \nonumber
\end{eqnarray}

The line element (\ref{KNBR}) with $  \phi \in [0,2\pi)$ contains a conical singularity, since the ratio of circumference to radius of a small circle around the axis at fixed $t$ and $r$ is $2\pi/ \mathcal{C}$ where $\mathcal{C}=1/(1+B^2\mu^2)$, on both half-axes, with a conical excess. Since both half-axes are affected equally, it can be removed either by restricting the period of the angular coordinate as $\Delta  \phi=2\pi\, \mathcal{C}$, or equivalently replace $  \phi\rightarrow \mathcal{C}\, \phi$ in (\ref{KNBR}). We use the former, keeping the  form (\ref{KNBR}). The effect of the scalar solutions  on the conical singularity will be handled later.  

The electromagnetic field is generated by the potential
\begin{eqnarray}\label{KNBRpot}
  &&\mathcal{A}=\frac{a}{\Omega}\left[-(1+k^2)B+\frac{r}{\Sigma}\,(mB\cos^2\theta-k)\right]dt\\
 && +\frac{1}{\Omega}\left[(1+k^2)a^2B+\frac{r}{\Sigma}\Big(
  ka^2\sin^2\theta-mB(r^2+a^2)\cos^2\theta  \Big)-kr-\frac1B\right]d  \phi+ \mathcal{A}_0 \nonumber
\end{eqnarray}
where $\mathcal{A}_0$ is a closed one form representing the gauge freedom. 

\subsubsection{Properties of the KNBR solution\label{seedprop}}
For later reference we collect the properties of the KNBR solution (\ref{KNBR}) \cite{Ovcharenko:2026tos}. The azimuth $\phi$ has period $2\pi\, \mathcal C$.   

\textbf{Algebraic type and singularities:} The only nonvanishing Weyl scalar is $\mathit \Psi_2$ \cite{Ovcharenko:2026tos}, so the spacetime is of type $D$, with a nonaligned electromagnetic field.  It has a ring curvature singularity at $\Sigma=0$, i.e. $r=0$, $\theta=\pi/2$.

\textbf{Horizon.} The horizons are the roots of $\Delta$, given by
\begin{equation}
r_{\pm}=\frac{m\pm \mu}{1+k^2-e^2/a^2},    
\end{equation}
where they are extremal for $\mu=0.$

\textbf{Axis:} Both half axes are regular for the period $2\pi \mathcal C$, $\mathcal C=1/(1+B^2 \mu^2)$, i.e, the seed has no conical singularities.

\textbf{Horizon quantities:} At $r_h=r_+$, with $I\equiv I_h=\Omega^2(r_+)$, horizon area $A_h$, surface gravity $\kappa_h$,  horizon angular velocity $\Omega_h$, temperature $T$, entropy $S$ and horizon charge  $Q_e$ are given by
\begin{eqnarray}
&&A_h=\frac{4\pi \mathcal C\, (r_h^2+a^2)}{I_h}, \qquad   \kappa_h=\frac{I_h\, \mu}{r_h^2+a^2},\qquad \varOmega_h=\frac{a}{r_h^2+a^2}, \label{seedthermo} \\
&&T=\frac{\kappa_h}{2\pi},\qquad S=\frac{A_h}{4}, \qquad 2TS=\mathcal C \mu, \qquad Q_e= \mathcal C e. \nonumber
\end{eqnarray}
The angular momentum, the horizon electrostatic potential and mass are discussed in \cite{Zhang:2026sgj}. 

\textbf{Symmetries:} The metric functions depend on $\theta$ only through $\cos^2\theta$,  so the seed is reflection symmetric about $\theta=\pi/2$. Besides  the Killing vectors $\partial_t$ and $\partial_\phi $, it admits a conformal Killing tensor \cite{Gray:2025lwy}, so that its null geodesics are separable. 

\textbf{Circular orbits:} For the Schwarzschild-BR subcase $a=e=0$, for which $k=-mB$, the ISCO and the photon orbits are known in closed form \cite{Xamidov:2026kqs,Kutlu:2026zqu}. For example, $r_{ISCO}=6m/(1-B^2m^2)$ in the radial coordinate $r'$ of \cite{Podolsky:2025tle}, which is related to that of (\ref{KNBR}) by $r=r'/(1+m B^2 r')$ \cite{Ovcharenko:2026tos}, so that in the coordinates (\ref{KNBR}) it reads $r_{\rm ISCO}=6 m/(1+5B^2m^2)$. Circular geodesics exist only for $Bm<2-\sqrt{3}$ \  \cite{Kutlu:2026zqu}.  

\subsection{Kerr-Newman-Bertotti-Robinson-Scalar Solution \label{KNBRS}}

In order to obtain the GR-scalar solution from KNBR seed (\ref{KNBR}), we identify the functions of the stationary line element (\ref{Stationarymetric}) from the original KNBR metric as
\begin{eqnarray}
   e^{2U}=\frac{Q-a^2P \sin^2\theta}{\Sigma \Omega^2},\ W=\frac{\sqrt{QP}\sin\theta}{\Omega^2},\ e^{2K}=\frac{\Sigma}{\Omega^2}e^{2U}. 
\end{eqnarray}
 In the region where $Q>0$ and $P>0$, the coordinate transformations $\bar R=\int dr/\sqrt{Q}$ and $\Theta=\int d\theta/\sqrt{P}$  bring the $(r,\theta)$ sector into conformally flat form,  $dr^2/Q+d\theta^2/P=d\bar R^2+d\Theta^2$, so that the KNBR line element (\ref{KNBR})  takes the form (\ref{Stationarymetric}).  Theorem \ref{TheoremGR} can then be applied, and transforming back to the original KNBR coordinates yields  the line element corresponding to Einstein-Maxwell-scalar theory 
\begin{eqnarray}\label{KNBRscalar}
&&ds^2=\frac{1}{\Omega^2}\left\{-\frac{Q}{\Sigma}\left(dt-a\sin^2\theta\,d \phi\right)^2+\Sigma\,  e^{2\mathcal{K}(r,\theta)}\left(\frac{dr^2}{Q}+\frac{d\theta^2}{P} \right) 
+\frac{P}{\Sigma}\sin^2\theta\left[a\,dt-(r^2+a^2)d \phi\right]^2\right\},
\end{eqnarray}
with the same metric functions and constants given in (\ref{metricfunctons},\ref{constants})  which reduces to the original KNBR solution for $\mathcal K=0$.

The effect of the free scalar field $\varphi$ is encoded in the metric function $\mathcal{K}$ in (\ref{KNBRscalar}), whereas the other metric functions and the Maxwell field are not affected. In order to fully determine the effect of the scalar field, the solutions of (\ref{scalarGRgen}) and  (\ref{quadGRgen}) should be obtained. Note that the obtained solutions are also solutions of Brans-Dicke theory in the Einstein frame after a rescaling of the scalar field. Corresponding solutions in the Jordan frame Brans-Dicke theory will be presented in section V. The solutions of the scalar equation can be grouped depending on how it is separated, such as  additive or multiplicative separation. The solutions can also be grouped  into three types, namely, Weyl type,  Legendre type, or line-rod type solutions. The general solutions of these three types are given below and important  special solutions of these  are presented in Table \ref{tab:EMSKNBR} below. 

\subsection{Solutions of the scalar field $\varphi$ and $\mathcal{K}$}

Now we obtain general solutions of the scalar equation (\ref{scalarGRgen}) 
which reduces to the flat axially symmetric Laplace equation  in the Weyl coordinates introduced below.
In the KNBR coordinates the equation has explicit form given by 
\begin{equation}\label{LaplaceKNBR}
  \partial_r\left[ \frac{Q \sin\theta}{\Omega^2}\varphi_{,r} \right] + \partial_\theta\left[ \frac{P \sin\theta}{\Omega^2}\varphi_{,\theta} \right]=0.  
\end{equation}
After obtaining the solutions of  (\ref{LaplaceKNBR}) and then integrating quadratures  (\ref{quadGRgen}), we will have complete  solutions. Since (\ref{LaplaceKNBR})  does not separate in ($r,\theta$) for $B\neq 0$,  we introduce the following transformations 
\begin{eqnarray}
&&h^2=\Delta+\mu^2 I,\quad S=\frac{\mu\,(\Delta' I-\Delta I')}{2h},\quad
x=\frac{h}{\mu\,\Omega},\quad y=\frac{S\cos\theta}{\mu\,\Omega},\label{xyKNBR}\\
&&W=\frac{\sqrt{QP}\,\sin\theta}{\Omega^2},\quad Z=\frac{h\,S\cos\theta}{\mu\,\Omega^2},\label{WeylKNBR}
\end{eqnarray}  
where $\mu$ is the constant defined above in (\ref{constants}), equal to half-length $\tfrac12|\Delta'(r_+)|$ of the horizon rod and a prime denotes $d/dr$.
Here $(W,Z)$
are the Weyl coordinates of the
seed and $(x,y)$ the corresponding prolate coordinates, 
\[
W=\mu\sqrt{(x^2-1)(1-y^2)},\quad Z=\mu xy,
\]
so that the horizon $Q=0$ is the rod $x=1$ ($W=0$), $|Z|<\mu$, and the two half axes are $y=\pm 1$. In the Weyl coordinates the scalar equation is the flat axisymmetric Laplace equation, and in the prolate coordinates it takes the form   
\begin{equation}\label{prolatelaplace}
   \partial_x\left[ \left(x^2-1 \right)\partial_x \varphi \right] +
   \partial_y\left[ \left(1-y^2 \right)\partial_y \varphi \right]=0. 
\end{equation}
This equation can have several solutions depending on the separation ansatz as we will present below. 

\subsubsection{Multiplicative Separation: Legendre type solutions }

The equation (\ref{prolatelaplace}) can  be separated by considering $\varphi=X(x)Y(y)$ to give
\begin{eqnarray}\label{Legendrex}
&& \tfrac{d}{dx}\left[ \left(x^2-1 \right)\tfrac{d}{dx} X \right]-l(l+1) X=0,\\
&& \tfrac{d}{dy}\left[ \left(1-y^2 \right)\tfrac{d}{dy} Y \right]+l(l+1) Y=0, \label{Legendrey}
\end{eqnarray}
where the separation constant has been written as $l(l+1)$. The equations  (\ref{Legendrex},\ref{Legendrey}) are the Legendre equations, whose solutions for fixed $l$ are given by
\begin{equation}\label{XYsol1}
X_l=  \alpha_l\, P_l(x)+\beta_l\, Q_l(x),\quad Y_l=\gamma_l P_l(y)+\delta_l\, Q_l(y),
\end{equation}
where $P_l$ and $Q_l$ are the Legendre functions of the first and second kind, respectively.
Regularity of $Y$ on the axis ($y=\pm 1$, i.e.\ $\theta=0$ or $\pi$) requires $l=0,1,2\ldots$ and selects the solution (\ref{XYsol1}) with $\delta_l=0$. 
Then, the general solution reads
\begin{equation}\label{LegendrePhi}
\varphi(r,\theta)= \sum_{l=0}^\infty \left[\alpha'_l\, P_l\left(\tfrac{h}{\mu \Omega}\right)+\beta'_l\, Q_l \left(\tfrac{h}{\mu \Omega}\right)\right] P_l\left(\tfrac{S\cos\theta}{\mu\Omega}\right) ,
\end{equation}
where $\alpha_l'=\alpha_l\,\gamma_l$ and $\beta_l'=\beta_l\,\gamma_l$. 
Note that in the solution the terms involving $\alpha_l'$ ($l\ge 1$) are regular on the horizon and grow at Weyl infinity ($x\rightarrow \infty$, i.e. $\Omega\rightarrow 0$ for $B \neq 0$) whereas $\beta_l'$ terms decay at Weyl infinity but are singular on the horizon. These properties will be exploited when we discuss the regularity of the solutions.
For $B\neq0$ the prolate coordinates (\ref{xyKNBR}) mix $r$ and $\theta$ through the common factor $\Omega^{-1}$, and the scalar equation does not separate in $(r,\theta)$ themselves. Only for the case $B=0$
they reduce to $x=(r-m)/\mu$, $y=\cos\theta$ so the solution is a product of functions of $r$ and $\theta$ alone. Various solutions of this type are given in Table \ref{tab:EMSKNBR}.

The general form of $\mathcal K$ is the line integral
\begin{equation}\label{Kline}
\mathcal K(r,\theta)=\int\Big[W\big(\varphi_{,W}^2-\varphi_{,Z}^2\big)\,dW+2W\,\varphi_{,W}\varphi_{,Z}\,dZ\Big],
\end{equation}
with $W$, $Z(r,\theta)$  given in (\ref{WeylKNBR}).

\subsubsection{Multiplicative separation: Weyl-type multipole solutions}

In the Weyl coordinates $W,Z$ of (\ref{WeylKNBR}), the scalar equation is the flat axisymmetric Laplace equation
\begin{equation}\label{weyllaplace}
\frac{1}{W}\, \partial_W \big( W\varphi_{,W} \big)+\varphi_{,ZZ}=0.     
\end{equation}
Introducing spherical coordinates in the  $(W,Z)$ half-plane, centered at $Z=z_0$ on the axis
\begin{equation}\label{Rvartheta}
W=R\,\sin\vartheta,\quad Z-z_0=R\, \cos \vartheta,\quad R\ge 0, \quad 0 \le \vartheta\le \pi \quad
\end{equation}
where $R$ is the Weyl distance from $z_0$ and $\vartheta$ is the polar angle in the $W-Z$ plane,
the Laplacian becomes
\begin{equation}\label{sphericallaplace}
   \frac{1}{R^2} \partial_R\left(R^2\partial_R \varphi \right)+\frac{1}{R^2 \sin\vartheta}\partial_\vartheta \left(\sin\vartheta \partial_\vartheta \varphi \right)=0.
\end{equation}
The equation separates for $\varphi=F(R)G(\vartheta)$, and imposing the regularity of the axis gives particular solutions $F\sim R^l$ or $ R^{-(l+1)}$ and $G \sim P_l(\cos \vartheta)$, so that the scalar field is found as
\begin{equation}
\varphi(r,\theta)=\sum_{l\ge0}\frac{q_l\,P_l(\cos \vartheta)}{R^{l+1}}+\sum_{l\ge1}\lambda_l\,R^lP_l(\cos \vartheta).\label{WeylPhi}
 \end{equation}
The solutions (\ref{WeylPhi}) can also be obtained from the Legendre type solutions (\ref{XYsol1}), by applying the asymptotic form of decaying Legendre functions
\begin{equation}
Q_l(x)\simeq \frac{2^l (l!)^2}{(2l+1)!}x^{-(l+1)},    
\end{equation}
and growing ones
\begin{equation}
P_l(x)\simeq \frac{(2l)!}{2^l(l!)^2}x^l
\end{equation}
in the limit $x\rightarrow \infty$, and, in addition  for decaying modes, half length of a source rod, $\ell\rightarrow 0$, with $\beta_l \ell^{l+1} $ fixed and $x \simeq R/\ell$, i.e., a source rod shrinking to a point.

By integrating quadratures, the metric function $\mathcal{K}$ becomes:
\begin{eqnarray}
\mathcal K(r,\theta)&=&\sum_{l,n\ge0}\frac{(l+1)(n+1)\,q_lq_n}{(l+n+2)\,R^{l+n+2}}\big(P_{l+1}P_{n+1}-P_lP_n\big) \label{WeylK}
+\sum_{l,n\ge1}\frac{ln\,\lambda_l\lambda_n}{l+n}\,R^{l+n}\big(P_lP_n-P_{l-1}P_{n-1}\big) 
\\
&+&\sum_{\substack{l\ge0,\ n\ge1 \\ n\neq l+1}}\frac{2(l+1)n}{l+1-n}\,q_l\lambda_n\,R^{n-l-1}\big(P_lP_n-P_{l+1}P_{n-1}\big) 
-2\sum_{l\ge0}q_l\lambda_{l+1}\sum_{j=0}^{l}(2j+1)\!\int_0^{\cos\vartheta}\!P_j^2(t)\,dt , \nonumber 
\end{eqnarray}
where $P_{l}\equiv P_l(\cos\vartheta)$. 
The last two sums are the cross terms between decaying and growing multipoles. 
It is valid for multipoles about a single center $z_0$. Superposing several centers requires evaluating the line integral (\ref{Kline}).

\subsubsection{Additive Separation: Line-rod type solutions}

Equation (\ref{prolatelaplace}) is separable if we define $\varphi=X(x)+Y(y)$, giving
\begin{eqnarray}
 \tfrac{d}{dx}\left[ \left(x^2-1 \right)\tfrac{d}{dx} X(x) \right]=c= \tfrac{d}{dy}\left[ \left(y^2-1 \right)\tfrac{d}{dy} Y(y) \right],
\end{eqnarray}
where $c$ is a constant. The solutions are found by integrating the equations twice, which give
\begin{equation}
  X=\frac c2\ln\left(x^2-1\right)-d\,Q_0(x),\qquad
  Y=\frac c2\ln\left(1-y^2\right)-f\,Q_0(y),
\end{equation}
where $d$ and $f$ are further constants and $Q_0(\xi)=\tfrac12\ln\left|\frac{1+\xi}{1-\xi}\right|$. Hence
\begin{equation}\label{scalarrod}
  \varphi(x,y)=\frac c2 \ln\big[(x^2-1)(1-y^2)\big]+ \frac d2 \ln \left(\frac{x-1}{x+1}\right)+ \frac f2 \ln \left(\frac{1-y}{1+y}\right).
\end{equation}
Each term in (\ref{scalarrod}) corresponds to a different configuration,  the first term represents an infinite line source along the whole axis (in the Jordan frame BD theory it corresponds to general power law solution of Kirezli and Delice \cite{Kirezli:2015wda},  with special cases given by  Tiwari   and  Nayak \cite{Tiwari:1976vc} and by Singh, Rai \cite{Singh:1979va}). The second term represents a  rod source on the horizon and corresponding  general rod  configuration is given in Table \ref{tab:EMSKNBR}. 
The last term represents semi-infinite line sources along the axis. Therefore (\ref{scalarrod}) represents a superposition of all three sources and setting corresponding constants $c,d$ or $f$ to zero removes the corresponding source from the solution. These solutions are summarized in Table \ref{tab:EMSKNBR}.

\begin{table}[!htbp]
\raggedright
\small
\renewcommand{\arraystretch}{1.2}
\caption{Scalar field $\varphi$ and auxiliary function $\mathcal K$ for the Einstein-Maxwell-scalar solutions (\ref{KNBRscalar}),  whose scalar fields are the KNBR counterparts of the classical Weyl type solutions \cite{Weyl:1917rtf,Chazy:1924,Curzon:1925,BachWeyl:1922,ErezRosen:1959,Zipoy:1966,Voorhees:1970} in the KNBR coordinates $(r,\theta)$.
$h$, $S$ are given in (\ref{xyKNBR}), $R$ and $\vartheta$ in (\ref{Rvartheta}); $R_i$ is defined as $R$ with $z_0\to z_i$, and $L=z_2-z_1$. Bach-Weyl ring type solution is written in Weyl coordinates where $W$, $Z$ are given in (\ref{WeylKNBR}) and $b$ is the ring radius; $\mathbf{K}(k)$ is the complete elliptic integral of the first kind with modulus $k$. In Chazy-Curzon solution below $q=-q_0$ of the general solution (\ref{WeylPhi}). Uniform gradient Weyl type solution and $l=1$ Legendre type solutions  are identical for $z_0=0$. The finite rod reduces to the horizon rod of (\ref{scalarrod}) for $z_{1,2}=\mp\mu$. }
\label{tab:EMSKNBR}
\begin{tabular}{p{4.3cm}p{5cm}p{8.2cm}}
\hline
source & $\varphi(r,\theta)$ & $e^{2\mathcal K}(r,\theta)$\\
\hline
\multicolumn{3}{l}{\emph{Weyl type (spherical multipoles at $z_0$)}}\\
general & (\ref{WeylPhi}) & $\mathcal K$ from (\ref{WeylK})\\
Chazy--Curzon & $-\dfrac{q}{R}$ & $\exp\Big\{-\dfrac{q^2\,QP\sin^2\theta}{\Omega^4R^4}\Big\}$\\
uniform gradient & $\lambda\Big(\dfrac{hS\cos\theta}{\mu\Omega^2}-z_0\Big)$ & $\exp\Big\{-\lambda^2\,\dfrac{QP\sin^2\theta}{\Omega^4}\Big\}$\\
(Bach-Weyl) ring source \label{ringsource} & $-\dfrac{2q}{\pi}\dfrac{\mathbf K(k)}{\sqrt{(W+b)^2+(Z-z_0)^2}}$,\newline
$k^2=\dfrac{4Wb}{(W+b)^2+(Z-z_0)^2}$ & $\mathcal K$ from (\ref{Kline}) by quadrature\\
\hline
\multicolumn{3}{l}{\emph{Legendre type (multiplicative separation in prolate coordinates)}}\\
general & (\ref{LegendrePhi}) & single modes below; cross terms from (\ref{Kline})\\
$l=1$ & $\lambda\,\dfrac{hS\cos\theta}{\mu\,\Omega^2}$ & $\exp\Big\{-\lambda^2\,\dfrac{QP\sin^2\theta}{\Omega^4}\Big\}$\\
$l=2$, regular horizon & $\alpha P_2\big(\frac{h}{\mu\Omega}\big)P_2\big(\frac{S\cos\theta}{\mu\Omega}\big)$ &
$\exp\Big\{-\frac{9\alpha^2}{8}\,\frac{QP\sin^2\theta}{\mu^2\Omega^4}\Big(\frac{9h^2S^2\cos^2\theta}{\mu^4\Omega^4}-\frac{h^2+S^2\cos^2\theta}{\mu^2\Omega^2}+1\Big)\Big\}$\\
horizon rod ($l=0$) & $\frac d2\ln\dfrac{h-\mu\Omega}{h+\mu\Omega}$ & $\left(\dfrac{\Delta P}{h^2-S^2\cos^2\theta}\right)^{d^2}$\\
\hline
\multicolumn{3}{l}{\emph{Additive separation in prolate coordinates}}\\
infinite line & $\frac c2\ln\dfrac{QP\sin^2\theta}{\mu^2\Omega^4}$ & $\left(\dfrac{QP\sin^2\theta}{\mu^2\Omega^4}\right)^{c^2}$\\
finite rod $[z_1,z_2]$ & $\frac d2\ln\dfrac{R_1+R_2-L}{R_1+R_2+L}$ & $\left[\dfrac{\left(R_1+R_2\right)^2-L^2}{4R_1R_2}\right]^{d^2}$\\
semi-infinite lines & $\frac f2\ln\dfrac{\mu\Omega-S\cos\theta}{\mu\Omega+S\cos\theta}$ & $\left(\dfrac{\mu^2I\sin^2\theta}{h^2-S^2\cos^2\theta}\right)^{f^2}$\\
\hline
\end{tabular}
\end{table}

\section{Properties of KNBR-scalar solution \label{SectionProperties}}

\subsection{Singularities}

Here we discuss how the scalar field affects the singularity behavior of KNBR solution. It is known that KNBR solution is singular only at Kerr like ring singularity  inside the horizon at $\Sigma=0$ and regular elsewhere. The scalar field is singular on the  sources. We use the null tetrad 
\begin{eqnarray}
&&k=\frac{\Omega}{\sqrt{2\Sigma Q}}\left[(r^2+a^2)\partial_t+a\partial_{ \phi} +e^{-\mathcal K}Q \partial_r \right],\nonumber \\  
&&l=\frac{\Omega}{\sqrt{2\Sigma Q}}\left[(r^2+a^2)\partial_t+a\partial_{ \phi} -e^{-\mathcal K}Q \partial_r \right], \label{NPtetrad}\\
&&m=\frac{\Omega}{\sqrt{2\Sigma P}}\left[a \sin \theta \partial_t+ \frac{1}{\sin\theta} \partial_{  \phi}+i e^{-\mathcal K}P \partial_\theta \right], \nonumber 
\end{eqnarray}
to present Weyl scalars
\begin{eqnarray}
&&\mathit{\Psi}_0=\mathit{\Psi}_4=\frac{\Omega^2 e^{-2\mathcal K}}{2\Sigma}\left[\frac{Q}{2} \mathcal{K}_{,rr}+\frac{P}{2}\left(\mathcal{K}_{,\theta\theta}-\cot\theta \mathcal{K}_{,\theta} \right) \right. 
\left. +\frac{Q}{\varrho}\mathcal{K}_{,r}-i a \sin\theta \frac{P}{\varrho}\mathcal{K}_{,\theta} \right],\\
&&\mathit{\Psi}_1=\mathit{\Psi}_3=-\frac{i \Omega^2 e^{-2\mathcal{K}} \sqrt{QP}}{\Sigma}\left[\left(\frac{\cot \theta}{4}+\frac{i a \sin \theta}{2\varrho}+\frac{P_{,\theta}}{8 P} \right)\mathcal{K}_{,r} \right.
\left. +\left( \frac{1}{2\varrho}-\frac{Q_{,r}}{8 Q}\right)\mathcal{K}_{,\theta}\right],\\
&&\mathit{\Psi}_2=\Omega^2 e^{-2\mathcal{K}}\left\{\frac{\mathit{\Psi}_2^{(0)}}{\Omega^2} -\frac{Q \mathcal{K}_{,rr}+2 Q_{,r}\mathcal{K}_{,r} + P \mathcal{K}_{,\theta\theta}+2P_{,\theta}\mathcal{K}_{,\theta}}{12 \Sigma} \right. 
\left. +\frac{Q \mathcal{K}_{,r}}{2\Sigma \varrho} -\left(\frac{\cot\theta}{4\Sigma}+\frac{i a \sin\theta}{2\Sigma \varrho} \right)P \mathcal{K}_{,\theta}\right\},
\end{eqnarray}
where 
\begin{equation}
\mathit{\Psi}_{2}^{(0)}=\frac{\Omega^2 \varrho^3}{12 \Sigma}\left[\left(\frac{Q}{\varrho^3}\right)_{,rr}+\left(\frac{(1-\xi^2)P}{\varrho^3}\right)_{,\xi \xi} \right],
\end{equation}
is the corresponding nonvanishing Weyl scalar for KNBR
spacetime with $\varrho=r+i a \xi$ so that $\Sigma=\varrho\bar\varrho$ with $\xi=\cos \theta$ and $\partial_\xi=-\sin^{-1}\theta\partial_\theta$.
Using  the Weyl invariants $I$, $J$  \cite{Stephani:2003tm}, we find $I^3-27 J^2\neq 0$, so the KNBR-scalar solution is algebraically general  (type $I$)  for generic $\mathcal K$,  and in the case of vanishing scalar, $\mathcal{K}=0$,  it reduces to type D where all Weyl components except $\mathit{\Psi_2}$ vanish. This is consistent with the rigidity results of Bixano and Matos \cite{Bixano:2026olh}, who showed that a nonconstant  ordinary (non-phantom) scalar field cannot be supported within the conformal-to-Carter (Pleba\'nski-Demia\'nski type) ansatz, at least for the bilinear and quadratic St\"ackel classes of conformal factors. Hence, a nontrivial scalar necessarily takes the solution out of this class, as happens here through $e^{2\mathcal K}$.

The Ricci scalar is found as
\begin{equation}
    R=-\frac{2\Omega^2 e^{-2\mathcal K}}{\Sigma} \Delta \mathcal K=2\,\left(  \nabla\varphi \right)^2, 
\end{equation}
where $\Delta=\left(\sqrt{Q}\partial_r \right)^2+\left(\sqrt{P}\partial_\theta \right)^2$ is the  Laplacian of the $(r,\theta)$ sector, and first equality is due to geometry  whereas the second  follows from the field equations .

These Weyl and Ricci scalars show that this spacetime contains a ring-like genuine singularity at $\Sigma=0$, inherited from KNBR solution, i.e. $r=0$ and $\theta=\pi/2$ for $a\neq 0$ and $r=0$ at $a=0$ with $\theta$ arbitrary, as in the Kerr spacetime.

This spacetime can have another genuine singularity when $e^{\mathcal{K}}=0$, or  derivatives of $\mathcal K$ or $  \nabla \varphi$ blow up.  Since each scalar solution has different functional form, each solution should be handled separately. Skipping the details, we present the results in Table \ref{tab:singular}.  These singularities vanish when scalar field  vanishes.

\begin{table}[ht]
\raggedright
\small
\caption{Singularity structure of KNBR-scalar solutions in addition to Kerr ring singularity of the seed, for the sources of Table~\ref{tab:EMSKNBR}. The horizon is the rod $W=0$, $|Z|<\mu$; the half-axes are $W=0$, $|Z|>\mu$. The singularities  discussed in this table are naked. The last column gives the asymptotic behavior of the scalar field.}

\label{tab:singular}
\begin{tabular}{p{4.85cm}p{3.00cm}p{4.00cm}p{2.0cm}p{1.8cm}}\hline
source & axis & horizon & exterior & infinity\\\hline
horizon rod, $Q_l(x)$ modes & regular & singular & -- & decaying\\
infinite line & singular & singular & -- & growing(log)\\
semi-infinite lines & singular half-axes & regular except poles & -- & bounded\\
finite rod, $z_1>\mu$ or $z_{2}<-\mu$ & singular segment & regular & -- & decaying\\
point source, $|z_0|<\mu$ & regular & singular circle & -- & decaying\\
point source, $|z_0|>\mu$ & regular except $z_0$ & regular & point $z_0$ & decaying\\
source off the axis (ring) & regular & regular & ring & decaying\\
growing modes & regular & regular & -- & growing\\
sources in a growing field & struts unless (\ref{balance}) & regular & sources & growing\\\hline
\end{tabular}
\end{table}

Note that the domain of the solutions we have presented is the outer region of the seed's horizon, $Q>0, W>0$, i.e. Boyer-Lindquist exterior patch $r_+<r<\infty$, so the inner ring singularity is a property of the seed. Here ``infinity'' refers to Weyl infinity, $x\to\infty$. When the horizon is singular, we cannot extend the domain to interior region, but for regular horizon, one can analytically extend the domain to the region inside the horizon. We will not pursue that direction in the present discussion. Hence, since they lie on or outside the horizon, all the curvature singularities presented in Table (\ref{tab:singular}) are naked singularities, and those outside the horizon  can  potentially be replaced with exterior regular bodies carrying scalar charge, which could be matched  to suitable interior solutions.  

The Maxwell field does not introduce  further singularities, since its components are those of the seed, and its invariants are just the invariants of the seed, rescaled with $e^{-2\mathcal K}$, which can diverge only where $\mathcal K\rightarrow -\infty$, i. e. at the scalar sources, apart from the seed's ring.

Apart from  the genuine curvature singularities, the conical singularities on the axis should also be determined. As we have discussed in Section \ref{KNBRreview}, the seed solution may also have a conical singularity unless the period of $\phi$ is restricted to $\Delta \phi=2\pi\, \mathcal{C}$. Hereafter, we assume this and focus on the conical singularity due to scalar field on the axis. For the cases where  $\varphi$ is smooth on the axis, the quadratures (\ref{quadGRgen}) give
$\partial\mathcal K=0$ along each source-free segment of the axis, so $\mathcal K$ takes a
constant value $\mathcal K_{0}$ there. A nonzero $\mathcal K_{0}$ produces the angle deficit 
\begin{equation}\label{conicaldeficit}
\delta_{\mathcal K}=2\pi\left(1-e^{-\mathcal K_{0}}\right),
\end{equation}
i.e.\ a cosmic string for $\mathcal K_{0}>0$ ($\delta_{\mathcal K}>0$) and a strut for $\mathcal K_{0}<0$ ($\delta_{\mathcal K}<0$), with tension $\delta_{\mathcal K}/8\pi$. If $\mathcal K$ takes the same value on the whole axis, the conical singularity due to scalar field can be removed by choosing this constant to be zero. For  the solutions having sources on some segments of the axis, the source free regions should have the same constant value, otherwise they lead to struts or strings. For growing and decaying multipoles of a single center, this condition corresponds to
\begin{equation}\label{balance}
  \sum_{l\ge0}(l+1)\,q_l\,\lambda_{l+1}=0.
\end{equation}
The result follows from evaluating (\ref{WeylK}) at $\cos \vartheta=\pm 1$, where $P_{n}(\pm 1)=(\pm 1)^n$, all terms except the last vanish, and the remaining integral gives  $\mathcal K=\mp 2 { \sum}_l{(l+1) q_l \lambda_{l+1}}$, opposite values on the two half-axes. Adding a constant so that $\mathcal K=0$ on the part of the axis on the horizon side of $z_0$, the far half axis has $\mathcal K=\mp 4 \sum_l (l+1)q_l \lambda_{l+1},$ which vanishes only under (\ref{balance}).
Two point charges $\varphi=-q_1/R_1-q_2/R_2$  located at $z_1$ and $z_2$ on the axis, on the other hand, give 
\begin{equation}\label{K12}
\mathcal K_{12}=\frac{2q_1 q_2}{(z_1-z_2)^2}\left[\frac{ W^2+(Z-z_1)(Z-z_2) }{R_1 R_2}-1\right],
\end{equation}
which vanishes on the axis outside the pair and equals $-4q_1 q_2/(z_1-z_2)^2$ between them. 
Hence, charges with the same sign result in a strut since $\delta_{\mathcal K} <0$ whereas with the opposite sign  there is  a string since $\delta_{\mathcal K}>0$. The free scalar produces an attraction for like charges or repulsion between opposite  charges, opposite to electrostatics.
\begin{figure}[ht]\centering
\includegraphics[width=0.9\textwidth]{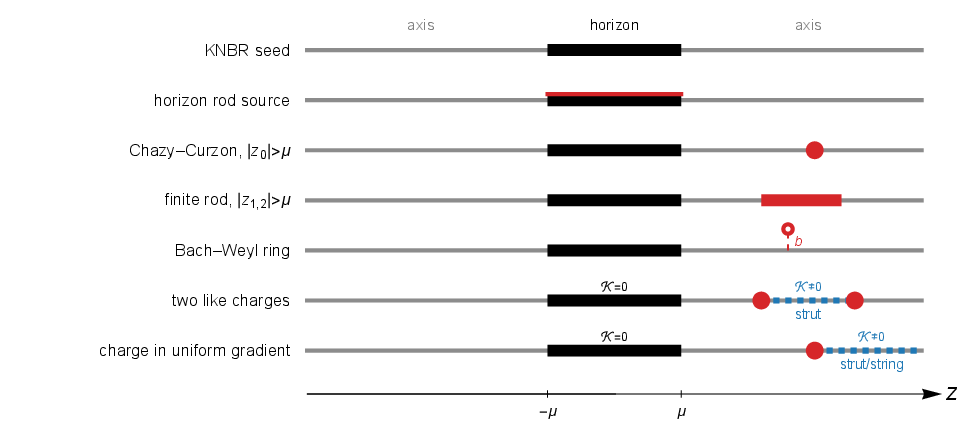}
\caption{Rod structure of KNBR scalar configurations in the Weyl coordinates: the horizon rod $|Z|<\mu$ (black) and the
two half-axes (grey), with the scalar sources in red: a source on the horizon rod, a Chazy-Curzon point and a finite rod
on the axis outside the horizon, a Bach-Weyl ring at Weyl radius $b$ off the axis, two like point charges, and a charge
in a uniform gradient. Two like charges require a strut between them, and a charge in a uniform gradient a strut or string on the far side of the charge (blue, $\mathcal K\neq0$). $\mathcal K=0$ on the rest of the axis.}
\label{fig:rods}
\end{figure}

\subsection {Distorted KNBR Black Holes with a free scalar field}

According to Liouville's theorem, any harmonic function, bounded above and below, defined on all $R^3$ must be constant. This corresponds to the flat Weyl space, containing the horizon rod and axis. Therefore, a nontrivial scalar must  either be singular somewhere or be unbounded at infinity. We see that, among the KNBR-scalar solutions, there are solutions where the scalar field  is smooth on the axis and horizon, except possibly isolated points or segments on the axis outside the horizon, with $\mathcal{K}$ vanishing there making them free of conical singularities as well. Hence, in those cases, the black hole itself is free of genuine singularities except the inner ring singularity, not related to the scalar field itself but originated from the seed solution, which is surrounded by an event horizon. 
Since the theorem cannot permit everywhere regular scalar solutions, we should have singularities outside the horizon or solution must be unbounded at infinity.
This differs from the usual definition of black holes in which an event horizon in an asymptotically flat (or (A)dS or  magnetized) spacetime hides all singularities. Therefore our solutions belong to the ``distorted" black holes \cite{Geroch:1982bv}, meaning, the black hole itself is regular but there are exterior sources or irregularities, which may possibly be replaced with regular exterior sources living  and interacting with this black hole. 

This is consistent with no hair theorems for a minimally coupled scalar \cite{Chase:1970omy,Bekenstein:1971hc}, and with  Hawking's theorem \cite{Hawking:1972qk} for BD theory, which exclude a nonconstant scalar field around asymptotically flat black holes when the scalar field is regular outside the event horizon.  The black holes we have found can evade these theorems since the KNBR spacetime is not asymptotically flat and also the scalar field can have singularities outside the black hole or unbounded at infinity.   

We present scalar field solutions supporting KNBR black holes in GR with a free scalar, which are also black holes in Einstein frame of BD theory, after rescaling the scalar. We list them in Tables \ref{tab:regularhorizon} and  \ref{tab:almostregular}, divided into two classes depending on whether the axis has isolated singularities or it is completely regular.

\begin{table}[ht]
\raggedright
\small
\renewcommand{\arraystretch}{1.5}
\caption{KNBR black holes with a scalar field, a regular horizon and no conical singularities, whose scalar has singularities on the axis outside the horizon. Corresponding $\mathcal K$ are given in Table \ref{tab:EMSKNBR}, it vanishes on the horizon and on the axis outside the sources, so that there are no conical singularities and the horizon quantities are those of the KNBR seed. 
}
\label{tab:regularhorizon}
\begin{tabular}{p{4.8cm}p{3.3cm}p{3.4cm}p{2.8cm}p{1.4cm}}
\hline
configuration & $\varphi$ & condition & singular set & infinity\\
\hline
Chazy--Curzon source & $-q/R$ & $|z_0|>\mu$ & point $z_0$ & decaying\\
decaying multipoles at one centre & $\sum_l q_lP_l(\cos\vartheta)/R^{l+1}$ & $|z_0|>\mu$ & point $z_0$ & decaying\\
finite rod & $\frac d2\ln\dfrac{R_1+R_2-L}{R_1+R_2+L}$ & $z_{1}>\mu$ or $z_2<-\mu$ & segment $[z_1,z_2]$ & decaying\\
sources in a growing field & (\ref{WeylPhi}) & $|z_0|>\mu$, (\ref{balance}) & point $z_0$ & growing\\
\hline
\end{tabular}
\end{table}

\begin{table}[ht]
\raggedright
\small
\renewcommand{\arraystretch}{1.5}
\caption{ KNBR black holes with a scalar field: configurations with a regular horizon and a completely regular axis. Corresponding $\mathcal K$ are given in Table \ref{tab:EMSKNBR}, it vanishes on the horizon and on the axis outside the sources, so that there are no conical singularities and the horizon quantities are those of the KNBR seed }
\label{tab:almostregular}
\begin{tabular}{p{3.7cm}p{4.0cm}p{4.8cm}p{1.4cm}p{1.4cm}}
\hline
configuration & $\varphi$ & condition & singular set & infinity\\
\hline
uniform gradient & $\lambda Z$ & -- & -- & growing\\
growing multipoles & $\sum_l\lambda_lR^lP_l(\cos \vartheta)$, or\ \ $\sum_l\alpha_lP_l(x)P_l(y)$ & -- & -- & growing\\
ring source off the axis & Bach--Weyl ring  & ring outside the horizon & ring & decaying\\
rings in a growing field & ring and growing modes & $\oint d\mathcal K=0$ around each ring & rings & growing\\
\hline
\end{tabular}
\end{table}

\subsubsection{ Parameters of  KNBR Black Holes in a Scalar Field}

\textbf{Quantities that do not change:} Since the value of the auxiliary metric function on the horizon vanishes, i.e.,  $\mathcal{K}_h=\mathcal{K}(0)=0$ on the horizon, distorted black holes share their  horizon properties with the KNBR black holes, therefore the horizon has the same location, area and intrinsic geometry.  If we represent the quantities corresponding to seed with subscript 0, then the surface gravity $\kappa=e^{-\mathcal K_h}\kappa_{0}=\kappa_0$ and temperature $T=\kappa/(2\pi)=T_0$ do not change. Moreover the ergosurface $g_{tt}=0$ is located at the same coordinate position as in the KNBR seed, with same topology, since $\mathcal K$ does not enter $g_{tt}$. The extremality condition stays the same. The irreducible mass  $M_{irr}=\sqrt{A_h/(16\pi)}$, where $A_h$ is the area of the black hole, is  also not changed. The angular velocity, angular momentum, electrostatic potential and  electric charge of the horizon are also those of the seed, for different reasons: the angular velocity and electrostatic potential involve only metric components that do not contain $\mathcal{K}$ and the  Maxwell potential of the seed, whereas in the integrals defining  the  angular momentum and electric charge the factor $e^{2\mathcal{K}}$ of $\sqrt{-  g}$ cancels against $  g^{rr}$. Moreover, since the scalar field is harmonic and smooth inside any surface enclosing only the black hole, Gauss' theorem implies that the scalar flux enclosing only the black hole vanishes, so the black hole carries no scalar charge and the scalar field originates from  sources  exterior to it. Consequently, all horizon quantities of the distorted black holes, $S$, $T$,
$\Omega_h$, $\Phi_h$, $J$ and $Q_e$ are those of the KNBR seed, in which some of them are listed in Section \ref{seedprop}. For the thermodynamics of KNBR black holes and its subcases, see \cite{Hu:2026slp, Kubiznak:2026uro, Zhang:2026sgj,Ovcharenko:2026tos}.

\textbf{Quantities that differ from the seed:}  Although the ergosurface does not change, its intrinsic geometry is distorted through $e^{2\mathcal K}$ in the $(r,\theta)$ directions. The other differences from seed are usually quantities related with exterior fields. The proper distances in $(r,\theta)$ directions scale with $e^{\mathcal K}$ so they differ from corresponding seed values. The singularities and algebraic type are also different, since there are singularities external to the horizon and the spacetime becomes algebraically general. Although the intrinsic geometry stays the same, the tidal field near the horizon is different, since the  transverse Weyl scalars do not vanish outside the horizon. We can say that distorted KNBR black holes are the ones distorted by the external scalar field.  The scalar field may also modify far region. For the growing modes, asymptotic behavior  changes whereas for decaying sources it is unaffected. The electromagnetic field and geodesics will be discussed in the following.

\subsection{Electromagnetic Field}

The form of the vector potential and hence Maxwell field does not depend on the scalar field directly, and the scalar field is also not directly coupled to the Maxwell field, whose energy-momentum tensor  is traceless. Hence all quantities built from $F_{\mu\nu}$ alone are unchanged: the electric charge, the magnetic flux through any surface, the horizon potential and the field lines, as curves in the $(r,\theta)$ plane.  But there is an indirect interaction via modified metric, namely the electromagnetic field felt by observers may depend on the scalar field through the metric function, $\mathcal{K}$. Since every nonzero component of $F_{\mu\nu}$ has one index in $(r,\theta)$ block, whose orthonormal legs carry the factor $e^{-\mathcal K}$, the field strengths measured by  static or zero-angular-momentum observers are rescaled as
\begin{equation}
    E_i=e^{-\mathcal K} E_i^0,\quad B_i=e^{-\mathcal K}B_i^0
\end{equation}
where subscript 0 corresponds to those of KNBR seed solution. The electromagnetic invariants and field energy density are scaled by $e^{-2\mathcal K}$. In the null tetrad (\ref{NPtetrad}), the Maxwell (NP) scalars $\Upsilon_n$ are given by
\begin{align}
\Upsilon_1&=\tfrac12F_{ab}(k^al^b+\bar m^am^b)
=\frac{\Omega^{2}e^{-\mathcal K}}{2\Sigma}
\Big[(r^{2}+a^{2})A_{t,r}+aA_{ \phi,r}-i\Big(a\sin\theta\,A_{t,\theta}+\frac{A_{ \phi,\theta}}{\sin\theta}\Big)\Big],\\
\Upsilon_0&=F_{ab}k^am^b=\Upsilon_2=F_{ab}\bar m^al^b 
=\frac{\Omega^{2}e^{-\mathcal K}}{2\Sigma\sqrt{QP}}
\Big[Q\Big(a\sin\theta\,A_{t,r}+\frac{A_{ \phi,r}}{\sin\theta}\Big)
-iP\big((r^{2}+a^{2})A_{t,\theta}+aA_{ \phi,\theta}\big)\Big],
\end{align}
i.e.\ $\Upsilon_n=e^{-\mathcal K}\Upsilon_n^{\rm(seed)}$; in the limit $B\rightarrow 0$, $\Upsilon_0=\Upsilon_2=0$ and
$\Upsilon_1=e/(2\varrho^{2})$.
For $B\neq0$, $\Upsilon_0=\Upsilon_2=O(B)\neq0$, hence the field of KNBR is non-aligned \cite{Ovcharenko:2026tos}, and the
scalar field, which only rescales all $\Upsilon_n$ by $e^{-\mathcal K}$, does not change this behavior.
The quadratic invariant $\Upsilon_0\Upsilon_2-\Upsilon_1^{2}=\tfrac18\big(F_{ab}F^{ab}+iF_{ab}{}^{*}F^{ab}\big)$ scales as $e^{-2\mathcal K}$, for the orientation $\epsilon_{tr\theta \phi}=+\sqrt{-g}$.

\begin{figure}[t]
\centering
\includegraphics[width=0.75\textwidth]{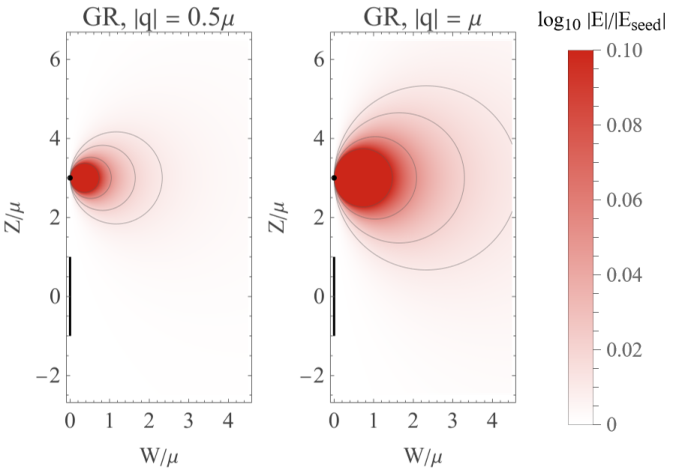}
\caption{Ratio of the magnetic field measured by static (or zero-angular-momentum) observers to that of the seed,
$\log_{10}|B|/|B_{\rm seed}|=\log_{10}e^{-\mathcal K}$, in the meridional $(W,Z)$ plane
for a Chazy-Curzon source on the axis at $z_0=3\mu$ (dot) with $|q|=0.5\mu$ (left) and $|q|=\mu$ (right); the thick line is the horizon rod. The field is amplified only near the source; the level curves are circles tangent to the axis at the source, so the field is unchanged on the axis and on the horizon. The ratio is independent of the sign of $q$ and
of the seed parameters $m,a,e,B$.}
\label{fig:EMsourceGR}
\end{figure}

On the axis, and on the horizon of black holes in a scalar field, since ${\mathcal{K}=0}$, the field, both electric and magnetic, is exactly that of KNBR. Near a decaying source, approached away from the axis, $\mathcal{K}<0$, and the field is amplified, as for the Chazy-Curzon source given in Table \ref{tab:EMSKNBR} (see Fig. \ref{fig:EMsourceGR}). For decaying sources $\mathcal K\rightarrow 0$ at infinity and the asymptotically homogeneous BR field is recovered, whereas for growing modes the field strength measured by local observers grows without bound away from the axis, hence these modes destroy the asymptotic homogeneity of the electromagnetic field.

\subsection{ Effect of the scalar field on geodesics}
Here we explore the geodesic structure of the solutions we have obtained in this work with the aim to explore the effects of the scalar field on the geodesics,  not a whole and detailed  analysis. The geodesics can be read from the line element (\ref{KNBRscalar}) for the Lagrangian $2\mathcal L=  g_{\mu\nu} \dot x^\mu \dot x^\nu=\epsilon$, where overdot denotes differentiation with respect to an affine parameter and $\epsilon=-1$ for timelike and $\epsilon=0$ for null
 geodesics. The canonical momenta can be defined as $p_\mu=  g_{\mu\nu}\dot x^\nu$.    Since the line element corresponds to a stationary and axisymmetric spacetime, $t$ and $ \phi$ are cyclic coordinates and corresponding  canonical momenta $p_t=-E$ and $p_{\phi}=L$ related with energy and azimuthal angular momentum are conserved. 
Consequently,  from the first integrals, we find that
\begin{eqnarray}
 &&\dot t=\frac{\Omega^2}{\Sigma}\left[ \frac{(r^2+a^2)(E(r^2+a^2)-a L)}{Q}+ \frac{a (L-a E \sin^2\theta) }{P}\right],\\
 &&\dot{\phi} =\frac{\Omega^2}{\Sigma} \left[\frac{L-a E \sin^2\theta}{P \sin^2\theta} + \frac{a  (E(r^2+a^2)-aL)}{Q} \right].
\end{eqnarray}
From the normalized Lagrangian itself we find the two dimensional potential equation
\begin{eqnarray}\label{geortheta}
 \frac{\dot{r}^2}{Q}+\frac{\dot{\theta}^2}{P}=\frac{\Omega^4 }{\Sigma^2 e^{2\mathcal K}}\left\{\frac{\left[E(r^2+a^2)-a L\right]^2}{Q}-\frac{\left(L-a E \sin^2\theta \right)^2}{P \sin^2\theta} \right\} +\epsilon\, \frac{\Omega^2}{\Sigma e^{2\mathcal K}},  
\end{eqnarray}
which is not separable since  the form of $\mathcal K$ given in Table {\ref{tab:EMSKNBR}} is a complicated inseparable function of $r$ and $\theta$, even though the seed has a conformal Carter form implying separability of null geodesics.

Even though equation  (\ref{geortheta}) is not separable, geodesics can be confined to the  plane $\theta=\pi/2$, if $\partial_\theta \mathcal{K}=0$ there.  The functions $P, \Omega$, and $\Sigma$ depend on $\theta$ only through  $\cos^2\theta$  and on the plane $\theta=\pi/2$ with $\dot{\theta}=0$, $\mathcal K$ enters the geodesics equation of $\theta$ coordinate only through the term $\partial_\theta \mathcal K\,   g_{rr} \dot{r}^2$. Therefore general noncircular equatorial geodesics exist if and only if  $\partial_\theta \mathcal{K}|_{\theta=\pi/2}=0$, which is valid in particular when $\mathcal K$ is even about $\theta=\pi/2$. This is the case for all the solutions listed in  Table \ref{tab:EMSKNBR} except the Chazy-Curzon source, Bach-Weyl ring  or general Weyl multipoles at $z_0\neq 0$,  a finite rod with $z_1\neq - z_2$, and Legendre or Weyl sums containing both even and odd $l$.   Equatorial circular geodesics $\dot{r}=\dot{\theta}=0$ do not depend on $\mathcal K$, so they exist for every solution  with energy, angular momentum and radii of the seed, including the innermost stable circular orbit (ISCO) and equatorial photon ring.

For geodesics confined to the equatorial plane, $\theta=\pi/2$, $\dot\theta=0$, ($\Sigma=r^2$, $P=1$, $\Omega^2=I$, $\mathcal{K}_{eq}\equiv\mathcal{K}(r,\theta=\pi/2)$),  equation (\ref{geortheta}) reduces to 
\begin{equation}
e^{2\mathcal{K}_{eq} }\dot{r}^2=\frac{I^2}{r^4}\left\{\left[E(r^2+a^2)-a L\right]^2-  \Delta \left[ I\,\left(L-a E  \right)^2  -\epsilon \, r^2 \right]   \right\}\equiv V(r),
\end{equation}
where the right hand side is the KNBR  seed result. Since $e^{2\mathcal{K}_{eq}}$ multiplies only $\dot{r}^2$, the turning points, circular orbits and their stability ($V=V'=0$ and $V''=0$ for the ISCO) are those of KNBR. The scalar field affects only the time scales: The radial and vertical epicyclic frequencies, measured in either proper or coordinate time, are both rescaled by the common factor $e^{-\mathcal K_{eq}}$, so that their ratio keeps its KNBR value. Quasi-periodic oscillation and nodal-precession frequencies, studied for the seed in \cite{Wang:2026czl,Rehman:2026rzq}, therefore carry an imprint of the scalar field even in GR.

\section{Brans-Dicke Theory and the Solution Generating Technique}

\subsection{Brans-Dicke Theory}
Brans-Dicke (BD) theory is one of the most studied modified theories
of gravity, replacing the Newton constant with a scalar, $ G_N \approx 1/\phi $,
a unique member of the general family of scalar-tensor theories.
Its action in the Jordan frame takes the following form
\[
S _{J B D} = \int \left( \phi R - \frac{\omega }{\phi} \nabla^{\mu} \phi \nabla _{\mu} \phi \right) \sqrt{\left| g \right|} d ^{4} x + \int  \mathcal{L}_{m} \left[ \psi,g \right] \sqrt{\left| g \right|} d ^{4} x\]
where $\phi$ is a free scalar, $R$ is the Ricci scalar, $\mathcal{L}_m$ is the matter Lagrangian, $g$ is the determinant of the metric tensor, $\nabla_\mu$
denotes a Riemannian covariant derivative operator and
$\psi$ denotes other fields that may be present in the spacetime. The complete field equations of BD theory in Jordan frame take the following form:
\begin{eqnarray}
 && G_{\mu\nu}=\frac{T_{\mu\nu}}{\phi}+\frac{\omega}{\phi^2}\left(\nabla_\mu \phi \nabla_\nu \phi-\frac{1}{2}g_{\mu\nu}\nabla^\lambda\phi \nabla_\lambda \phi \right)+\frac{1}{\phi}\left(\nabla_\mu\nabla_\nu \phi -g_{\mu\nu}\Box \phi\right), \quad \quad \\
 && (2\omega+3)\,\Box \phi=T, \label{scalare}
\end{eqnarray}
where $T_{\mu\nu}$ is the energy-momentum tensor of any fields present and $T=T^\mu_{\phantom{\mu}\mu}$ is its trace.
Although
we mainly use this frame, 
a conformal transformation brings the theory 
into other frames,  in particular the  Einstein frame 
\begin{equation}\label{actionE}
    S _{E} = \int \left( \tilde {R} - \frac{1}{2}   \tilde \nabla^\mu \Phi  \tilde \nabla _{\mu} \Phi \right)\, \sqrt{\left|  {\tilde g} \right|} d^4x +\int \mathcal{L}_{m} \left[  {\psi},\Phi,  \tilde g \right] \sqrt{\left|  {\tilde g} \right|} d ^{4} x .
\end{equation}
The conformal  transformation  relating the Jordan frame to Einstein frame  is
\begin{equation} \label{conftrans}
 \tilde g_{\mu\nu}=\phi\,  g_{\mu\nu},\quad \Phi=\sqrt{2\omega+3}\,\ln \phi.
\end{equation}
Notice that the conformal transformation makes matter coupling nonminimal, since in general  matter Lagrangian in this frame also depends on the scalar field $\Phi$, unless it is conformally invariant.
Indeed, as a matter Lagrangian we consider a Maxwell field,  given by
\begin{equation}\label{Maxwellagrangian}
\mathcal{L}_m=-F^{\mu\nu}F_{\mu\nu},
\end{equation}
since it is conformally invariant, this term has the same form in both frames. The energy momentum tensor of the Maxwell field  in BD field equations is $T_{\mu\nu}=\kappa T_{\mu\nu}^F$, with $T_{\mu\nu}^F$   given in (\ref{TFmunu}) and $\kappa=1/2$.
It has the same form in both frames and its trace vanishes identically in four dimensions, i.e. $T=0$.
In this part we mainly use Jordan frame, but present corresponding Einstein  frame results whenever it is appropriate.

The action (\ref{actionEH})  of General Relativity with a free scalar, $\varphi$, and  Einstein frame BD theory (\ref{actionE}) coincide  when in vacuum or in the presence of conformal matter distribution, since  the action (\ref{actionE}) reduces to Einstein-Hilbert action given in (\ref{actionEH}), when we carry the scalar term and add the Maxwell lagrangian (\ref{Maxwellagrangian}) to the matter part with the identification   $\tilde g_{\mu\nu}=g_{\mu\nu}^{\rm GR}$, $\varphi=\Phi/{2}$ and $\kappa=1/2$ so that the field equations (\ref{G},\ref{BoxES},\ref{Maxwell}) are the same in both theories.

Note that this equivalence is valid in the level of action, field equations, or for null geodesics, but it is lost, when, for example, considering motion of massive test particles, whose action is not conformally invariant. 
Since in this work we have Maxwell field as a source, we can employ this equivalence to use the results of GR  with a free scalar case directly in the Einstein frame or by employing a conformal transformation to Jordan frame of BD theory.

\subsubsection{Reducing BD-Maxwell equations to
Laplace equation and quadratures \label{EGmethodBJBD}}

Here we review the corresponding Jordan-frame BD version of the Eriş-Gürses method we have employed in the GR part,  for an axially symmetric line element (\ref{Stationarymetric}) and vector potential (\ref{vecpot}).
For the Brans-Dicke-Maxwell theory, Kirezli and Delice \cite{Kirezli:2015wda},
by using an unusual form of the axial symmetric
metric \cite{Charmousis:2006fx,Astorino:2012zm}, are able to obtain
Ernst equations from the BD-Maxwell equations and derive the JBD counterpart of the Eriş-Gürses method. The reduction to Ernst from BD equations was already known \cite{Astorino:2013xc,Chatterjee,Tsuchida:1998uv}. A special case of this method, based on relating $\phi$ as a power of  $W$, was presented by Tiwari-Nayak \cite{Tiwari:1976vc} and Singh and Rai \cite{Singh:1979va}. A two parameter generalization of this special case  giving rise to power law type relations between metric function $W$ and scalar field $\phi$, is also presented by Kirezli and Delice \cite{Kirezli:2015wda}. 

Let us summarize the procedure here for completeness. 
The  full Brans-Dicke-Maxwell field equations of the line element (\ref{Stationarymetric}) and given 
vector potential can be found in Appendix (\ref{AppendixIa}) together with the notation employed.  An important consequence of the field equations is that the product $W\phi$ is harmonic, 
\begin{equation}
  \Delta(W\phi)=0.  
\end{equation}
It was shown that the field equations can be transformed into an Ernst like system (\ref{ErnstBD}) in Appendix (\ref{AppendixIa},\ref{AppendixIb}). We see further that if we define 
$U=U_E-\frac{1}{2}\ln\phi$, $W=W_E/\phi$, $A=A_E$, $A_0=A_{0E}$, $A_3=A_{3E}$ in (\ref{ErnstBD}) , then we obtain 
\begin{align} \label{Ernst}
 e^{2U_E}\,\dv \left(W_E\nabla\mathcal E\right)&=W_E\left(\nabla\mathcal E+2\Psi^*\nabla\Psi\right)\cdot\nabla\mathcal E,\\
 e^{2U_E}\,\dv \left(W_E\nabla\Psi\right)&=W_E\left(\nabla\mathcal E+2\Psi^*\nabla\Psi\right)\cdot\nabla\Psi,\nonumber
\end{align}
This is nothing but Ernst equations \cite{Ernst:1967wx} of a stationary axially symmetric line element (\ref{Stationarymetric}) with a Maxwell field (\ref{vecpot}) derived from the corresponding Einstein-Maxwell equations, for the metric functions having subscripts, $E$, and the variables $\mathcal E$ and $\Psi$ are described in (\ref{ErnstBtwits},\ref{Ernstdef}) with  intended variable changes applied.

The immediate result of this observation is that any variables solving those Ernst equations also solve corresponding BD-Maxwell equations if the remaining BD equations are also satisfied. This leads to the following theorem.

\begin{theorem} \label{theorem1}
Let $K_E$, $U_E$, $W_E$, $A_E$, $A_{0E}$ and $A_{3E}$ be the metric and electromagnetic field variables of an Einstein-Maxwell electrovacuum solution of the line element (\ref{Stationarymetric}) and vector potential  (\ref{vecpot}), with $W_E$ nonconstant. Let $\phi$ be any solution of the linear weighted Laplace equation for $\ln \phi$ given by
\begin{equation} \label{scalarint}
 \dv\left( W \nabla \phi \right)=\dv \left( W_E \nabla\ln \phi \right) = 0,  
\end{equation}
and let $\mathcal K$ be obtained by the quadratures  
\begin{eqnarray}\label{quadrature1}
&&W_{E,\rho}\, \mathcal{K}_{,\rho} - W_{E,z}\,\mathcal{K}_{,z} = \frac{2\omega+3}{4}W_E \left[ \left(\frac{\phi_{,\rho}}{\phi}\right)^2-\left(\frac{\phi_{,z}}{\phi}\right)^2 \right], \\
&&W_{E,z}\, \mathcal{K}_{,\rho} + W_{E,\rho}\,\mathcal{K}_{,z}=\frac{2\omega+3}{2}W_E \frac{\phi_{,\rho}\phi_{,z}}{\phi^2},\label{quadrature2}
\end{eqnarray}
whose integrability is guaranteed by (\ref{scalarint}) and harmonicity of $W_E$. Then, 
$K=K_E+\mathcal{K}-\ln \phi$, $U=U_E-\frac{1}{2}\ln\phi$, $W=W_E/\phi$, $A=A_E$, $A_0=A_{0E}$, $A_3=A_{3E}$, together with $\phi$, constitute a solution of the Brans-Dicke-Maxwell equations in the Jordan frame.  
\end{theorem}

As a consequence of (\ref{scalarint})--(\ref{quadrature2}), $\mathcal K$ also satisfies the Poisson equation 
\begin{equation}\label{Kpoisson}
\Delta\mathcal K+\frac{2\omega+3}{4} |\vec\nabla\ln\phi|^2=0,
\end{equation}
where $\Delta$ is the flat two-dimensional Laplacian. This form holds in any isothermal coordinates. It determines $\mathcal K$ up to a
harmonic function, which is fixed by the quadratures (or by requiring boundary conditions, such as regularity on the axis or, for asymptotically flat seeds, asymptotic flatness).

The line element satisfying BDM field equations can be written in a compact form as
\begin{eqnarray}
    ds^2&=&\phi^{-1}\left[-e^{2U_E}\left( dt+A_E d \tilde \phi\right)^2 + e^{2\mathcal{K}(\rho,z)}e^{2(K_E-U_E)}\left(d\rho^2+dz^2 \right) \right. 
    \left. +e^{-2U_E}W_E^2\, d\tilde  \phi^2 \phantom{\frac{a}{b}}  \right], \label{BDsolmetric}
\end{eqnarray}
and $\phi$ solves (\ref{scalarint}), $\mathcal{K}$ is found by quadratures (\ref{quadrature1},\ref{quadrature2})   and vector potential is (\ref{vecpot}) with $A_0=A_{0E}$, $A_3=A_{3E}$. To avoid confusion with the BD scalar $\phi$, the azimuth angle is represented  hereafter  with $\tilde \phi$.

Under the conformal transformation (\ref{conftrans}),  Theorem \ref{theorem1} reduces to Theorem \ref{TheoremGR} and the weighted Laplace   equation (\ref{scalarint}) and quadratures (\ref{quadrature1},\ref{quadrature2})   becomes  (\ref{scalarGRgen}) and (\ref{quadGRgen}) so that  (\ref{BDsolmetric}) becomes (\ref{GRsolmetric}). This completes the proof of Eriş-Gürses method for Einstein-frame.

We have reviewed the general scheme for obtaining axially symmetric solutions of BD-Maxwell theory from a corresponding Einstein-Maxwell seed solution. Now,  let us use it to obtain  Brans-Dicke version of recently discovered Kerr-Newman-Bertotti-Robinson (KNBRBD) type solutions. Physically relevant and interesting  properties of this solution make   its BD versions worth investigating.
 
\subsection{Kerr-Newman-Bertotti-Robinson type solutions in Brans-Dicke Theory}

In summary, applying the Theorem \ref{theorem1} using isothermal coordinates,
 and then returning to the original coordinates, the KNBRBD solution in Jordan frame reads 
\begin{eqnarray}
&&ds^2=\frac{1}{\phi\,\Omega^2}\left\{-\frac{Q}{\Sigma}\left(dt-a\sin^2\theta\,d \tilde \phi\right)^2+\Sigma  e^{2\mathcal{K}(r,\theta)}\left(\frac{dr^2}{Q}+\frac{d\theta^2}{P} \right) \right. \label{KNBRBD} 
\left. 
+\frac{P}{\Sigma}\sin^2\theta\left[a\,dt-(r^2+a^2)d \tilde \phi\right]^2\right\},\nonumber
\end{eqnarray}
where the metric functions are given in (\ref{metricfunctons}) and other constants are given in (\ref{constants}). 

The scalar field equation (\ref{scalarint}) reduces to GR equation (\ref{scalarGRgen}), so that every GR solution gives a BD solution via  
\begin{equation}\label{BDvarphi}
\ln \phi= \frac{2\varphi}{\sqrt{2\omega+3}},
\end{equation}
with the same  $\mathcal{K}$. Hence the solutions in Table \ref{tab:EMSKNBR} give the JBD scalar field through (\ref{BDvarphi})  with $\mathcal{K}$ unchanged.

\subsection{Properties of BD KNBR solutions}

Here we discuss properties of KNBRBD solution in comparison with GR solution and also with Einstein frame solution. Although both theories equivalent in action for conformally invariant matter fields or vacuum, the role of the scalar field is fundamentally different. In GR the free scalar $\varphi$ is a part of the matter fields and  source of curvature via Einstein equations, whereas in  BD theory it is a part of gravitational interaction, a partner of the metric, not a physical matter field.  Despite this difference, there are a lot of common properties  solutions of both theories share, together with some differences. Here we list some of them in comparison with properties of GR solution discussed in Section \ref{SectionProperties}. 

\subsubsection{Singularity, Algebraic and Rod Structure and Electromagnetic Field}

The BD scalar $\phi$ is smooth and positive whenever GR one, $\varphi$, is smooth due to (\ref{BDvarphi}). So their behavior may be different only at the values where $\varphi$ is not regular: at the sources where $\varphi$ is singular or  at infinities, $\varphi\rightarrow \pm \infty$, where $\phi \to \infty$ or $\phi \rightarrow 0$. Hence, there is no new singularity due to $\phi$, and the singularities given in Table {\ref{tab:singular}} are also valid for BD theory. Their singularity character may differ, since power law singularities in $\varphi$ becomes exponential in JBD theory,  due to $\phi=e^{2\varphi/\sqrt{2\omega+3}}$. The  infinity behavior of Table {\ref{tab:singular}}  will be different, logarithmic growth  become power law  and  power law growth should be replaced with exponential, more catastrophic, growth. For logarithmic (rod-line) sources, there is a window ($-3/2<\omega\le-11/8$) where the source is singular in GR but not singular in JBD theory. This can be seen for example for  $\phi=\rho^{2c/s}$, 
$\mathcal{K}=c^2\ln \rho$ with $s=\sqrt{2\omega+3}$, the Kretschmann scalar is $\mathit K=\rho^{-4(1-c/s+c^2)}\times \mbox{a nonzero polynomial}.$ This term is not singular if $(1-c/s+c^2)\le 0$, which needs $s\le 1/2 (\omega\le -11/8)$, in agreement with the condition found for line sources on Weyl and Bertotti-Robinson backgrounds in \cite{Kirezli:2016nji}.  But in those cases the source is at infinite proper distance at $t=\mbox{constant}$ hypersurfaces, since, for example $L=\int_0^{\rho_0} \phi^{-1/2}\exp{(\mathcal K)} \mbox{d} \rho$ diverges in that limit. Point and ring sources remain singular in both frames, with a direction-dependent divergence in the Jordan frame.

Since the Weyl tensor $C^\mu_{\nu\lambda\kappa}$ is conformally invariant, the principle null directions, and hence Petrov type are the same with GR. The KNBRBD solutions are Petrov type $I$ for nonconstant $\phi$, since $\mathit \Psi_n=\phi \Psi_n^{GR} $ in the conformally rescaled tetrad.  

The rod structure also does not change in JBD theory where $\phi$ is finite.

\begin{figure}[!htb]
\centering
\includegraphics[width=0.75\textwidth]{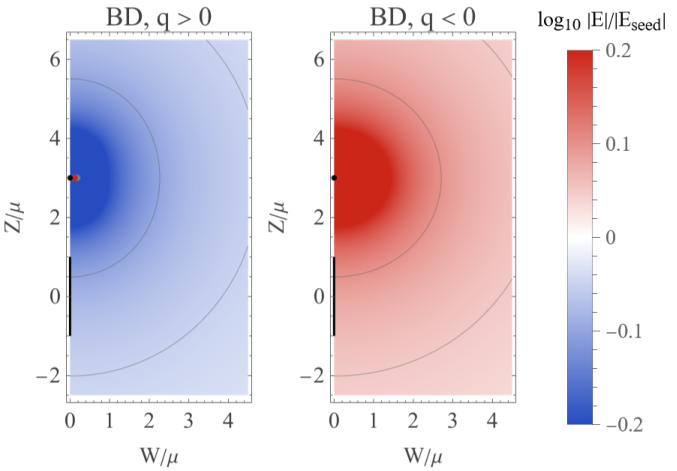}
\caption{Same as Fig.~\ref{fig:EMsourceGR} in the Jordan frame of Brans--Dicke theory
($\omega=0$, Chazy-Curzon source $\varphi=-q/R$ with $|q|=0.5\mu$, mapped through (\ref{BDvarphi})), where $|B|/|B_{\rm seed}|=\phi\,e^{-\mathcal K}$, for $q>0$ (left) and $q<0$ (right). The factor $\phi$ suppresses or enhances the field around the source, depending on the sign of $q$, with level curves concentric about it, and it changes the field on the horizon as well; for $q>0$, $e^{-\mathcal K}$ dominates only in a small
region next to the source.}
\label{fig:EMsourceBD}
\end{figure}

As in GR, the Maxwell potential and Faraday tensor, fluxes, horizon potential   and field lines are those of the seed. The fields measured by local observers feel an additional factor $\phi$, $E_i=\phi e^{-\mathcal K} E_i^{0}$, $B_i=\phi e^{-\mathcal K} B_i^0$, and the invariants scale as $\phi^2e^{-2\mathcal K}$. Especially, the field on the horizon and on the axis differs from that of KNBR by  $\phi$ (Fig.\ref{fig:EMsourceBD}), while the non aligned property of the field is unchanged.

\subsection{Distorted KNBR black holes in Jordan-Brans-Dicke Theory }

The KNBR black holes in external scalar field given in Tables  \ref{tab:regularhorizon} and \ref{tab:almostregular}  for GR are also black hole solutions of Brans-Dicke theory, both in Einstein and Jordan frame. Since $\phi$ is positive and smooth on and outside the horizon and away from the sources, $Q=0$ is a regular Killing horizon of the Jordan metric with the generator of the seed. Its temperature is that of KNBR and its Wald entropy $ 1/4\oint\phi\, dA$ equals the seed's. Unlike in GR or in the Einstein frame BD black holes, however, the horizon geometry is deformed in Jordan frame, since $dA=\phi^{-1} dA^{GR}$. Hence, in the Jordan frame, these are distorted black holes in the sense of Geroch and Hartle:  the intrinsic geometry of the horizon is deformed by the BD scalar field,  while its temperature and Wald entropy remain those of the seed.

More precisely, all geometric properties of the horizon, its area, areal radius, circumferences and intrinsic curvature, depend on the scalar field and differ from those of the seed. On the other hand, the location of the horizon,  $r=r_+,$ the quantities defined by the Killing vectors and charges ($T, \Omega_h, \Phi_h, Q_e, J$) and the Wald entropy are unchanged, and the black hole carries no scalar charge. Similarly, the ergosurface lies at the same coordinate position as in the seed, but its intrinsic geometry is modified, through $e^{2\mathcal K}$  in the ($r,\theta$) directions as in GR, and additionally through the factor $\phi^{-1}$.  As in GR, solutions with a scalar sourced on the horizon rod do not describe black holes for $2\omega+3>0$. Black holes with regular horizons of this type exist only for  $\omega<-3/2$ \cite{Campanelli:1993sm,Kim:1998hc,park}.

The existence of these black hole solutions in BD does not contradict the Hawking theorem, since the exterior spacetime is not asymptotically flat and the scalar field either contains exterior sources or is unbounded at infinity. 

\begin{figure}[ht]\centering
\includegraphics[width=0.96\textwidth]{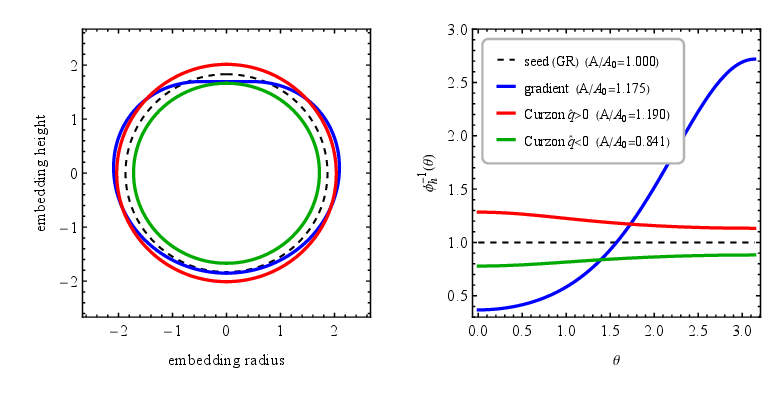}
\caption{Jordan frame horizon of KNBR black holes for the seed $m=1$, $a=0.5,$ $e=0.3$, $B=0.2$. The scalar field configurations are:  a uniform gradient with $\hat \lambda \mu= 1$ (blue) and  Chazy-Curzon sources  at $z_0=3\mu$ with $\hat q=\pm 0.5 \mu$ (red/green), compared with the KNBR seed (dashed),  whose horizon is also that of GR with an external scalar field. Left: Isometric embedding in $E^3$ (north pole up). Right:  The factor $\phi_h^{-1}=dA/dA_0$ along the horizon. The results depend on $\omega$ only through    $\hat \lambda=2\lambda/\sqrt{2\omega+3}$,  and  $\hat q=2q/\sqrt{2\omega+3}$. The ratios $A/A_0$ of the horizon area to that of seed are given in the legend, while the Wald entropy equals that of the seed in all cases.  }
\label{horizonBD}
\end{figure}

In Figure \ref{horizonBD}, the dependence of the horizon geometry on the  scalar field  in Jordan frame BD theory for particular uniform gradient  and Chazy-Curzon solutions are plotted in the left figure. The parameter values are chosen such that the distortions are clearly visible. In the Chazy-Curzon case the scalar field mainly enlarges or shrinks the horizon, depending on the sign of $\hat q$, whereas in the uniform gradient also flattens it on the side where $\phi>1$. The right panel shows that  the scalar field redistributes the horizon area between poles by the factor $\phi_h^{-1}(\theta)$, while also changing its total size.

\subsection{Motion of test particles in KNBR-BD solutions}

Null geodesics  coincide in GR with a free scalar and  BD theory. The differences emerge between GR and BD theories when we consider motion of particles having nonzero rest mass \cite{Brans:1961sx}.  Massive test particles follow geodesics in GR with a scalar  but for Einstein frame BD theory the particles  do not follow geodesics but feel a "fifth  force" \cite{Damour:1992we,Faraoni:2006fx}. For BD theory, the frame where test particles follow geodesics is the Jordan frame, which is equivalent to test particle motion in Einstein frame in which a variable mass should be employed \cite{Dicke:1961gz}. The fact that massive particles feel the BD scalar is as old as the theory itself. In the weak field limit the perihelion advance and light deflection depend on $\omega$ \cite{Brans:1961sx, Weinberg:1972kfs,Will:1993hxu,Will:2014kxa}, which gives the bound $\omega\gtrsim 4\times 10^4$ from the Cassini experiment \cite{Bertotti:2003rm}. In the strong field, circular orbits and the ISCO in the Jordan frame were studied in \cite{Pappas:2015npa,Kirezli:2015wda,Kirezli:2016nji,Chauvineau:2017bzn}.

Let us derive geodesics of test particles in the Jordan frame and compare with corresponding GR-scalar  solutions. Test particles follow the geodesics of the line element (\ref{KNBRBD}). Since the Killing vectors are the same with GR case, the energy $E=-p_t$ and the angular momentum $L=p_{\tilde\phi}$ are conserved.  The first integrals of $\dot t$ and $\dot{\tilde \phi}$ ($\tilde \phi$ denotes the azimuth) are those of GR case multiplied by $\phi$, given by
\begin{eqnarray}
 &&\dot t=\frac{\phi\, \Omega^2}{\Sigma}\left[ \frac{(r^2+a^2)(E(r^2+a^2)-a L)}{Q}+ \frac{a (L-a E \sin^2\theta) }{P}\right],\\
 &&\dot{\tilde{\phi}} =\frac{\phi\, \Omega^2}{\Sigma} \left[\frac{L-a E \sin^2\theta}{P \sin^2\theta} + \frac{a  (E(r^2+a^2)-aL)}{Q} \right].
\end{eqnarray}
From the Lagrangian itself the two dimensional potential equation is modified by the BD scalar $\phi$ as
\begin{eqnarray}\label{geoBD}
 \frac{e^{2\mathcal K} \Sigma^2}{\phi^2 \, \Omega^4}\left( \frac{\dot r
 ^2}{Q}+\frac{\dot\theta^2}{P}\right)=  \frac{\left[E(r^2+a^2)-a\,L\right]^2}{Q}-\frac{\left(L-a E\sin^2\theta \right)^2}{P \sin^2\theta}
 +\epsilon \,\frac{\Sigma}{\phi\, \Omega^2},
\end{eqnarray}
which differs from (\ref{geortheta}) by  its dependence of the BD scalar $\phi$ in the expressions. This equation is again not separable for the nontrivial solutions we have obtained for BD case. For null geodesics, $\epsilon=0$, right hand side becomes the expressions of GR, as it should be.

Geodesics can be confined to the equatorial plane only if both $\partial_\theta \mathcal K$ and $\partial_\theta \phi$ vanish at $\theta=\pi/2,$ since geodesics equation for $\theta$ involves those terms. Unlike in GR, where scalar fields can be both even or odd  under reflections, here the scalar field must be even about the equatorial plane. Circular equatorial orbits also require $\partial_\theta\phi=0,$ since line element involves the scalar field.  This excludes the scalar fields that are odd under reflection, which are allowed in GR: the uniform gradient, odd multipoles and Legendre modes, and semi-infinite line sources. For these, unlike in GR, not even circular  equatorial orbits exist.    

On the equatorial plane, the radial geodesics equation becomes
\begin{equation}
 \frac{e^{2\mathcal K_{eq}}}{\phi_{eq}^2}\,\dot r^2 = \frac{I^2}{r^4}\left\{\left[E(r^2+a^2)-a L\right]^2-  \Delta \left[ I\,\left(L-a E  \right)^2  -\epsilon \,\frac{r^2}{\phi_{eq}} \right]   \right\}\equiv V_{\rm BD}(r),
\end{equation}
where $\phi_{eq}=\phi(r,\theta=\pi/2)$. For photons ($\epsilon=0$) $V_{\rm BD}$ equals  the seed potential, so the photon ring is that of the seed  and, since locally measured angles are conformally invariant, so is the angular size of the shadows seen by a given observer. For massive test particles, $\epsilon=-1$, since the potential involves $\phi_{eq}(r)$, the circular orbits and ISCO, given by $V_{\rm BD}=V'_{\rm BD}=0$, and $V''_{\rm BD}=0$, are modified  in comparison with their KNBR values.  This modification is controlled by  $\phi=\exp(2\varphi/\sqrt{2\omega+3})$,  hence vanishes as $\omega \rightarrow \infty.$

\begin{figure}[t]
\centering
\includegraphics[width=0.6\textwidth]{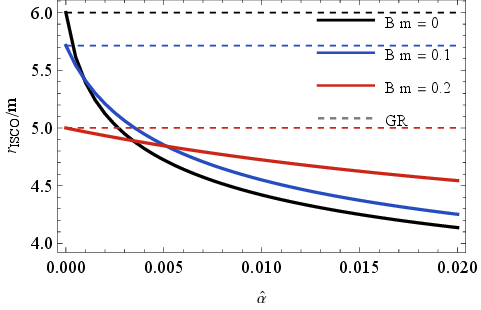}
\caption{ISCO radius of the Schwarzschild-BR black hole ($a=e=0$) in the presence of the growing $l=2$ Legendre mode $\varphi=\alpha P_2(x)P_2(y)$, as a function of $\hat\alpha=2\alpha/\sqrt{2\omega+3}$, for
$Bm=0,\,0.1,\,0.2$, in the coordinates of (\ref{KNBR}).  Solid lines: Jordan frame of Brans--Dicke theory. Dashed lines: GR with the
same scalar configuration, where $r_{\rm ISCO}$ equals the seed value $6m/(1+5B^2m^2)$ for
any scalar field. The Brans--Dicke curves start from these values at $\hat\alpha=0$.}
\label{fig:ISCO}
\end{figure}

As an illustration, Fig.~\ref{fig:ISCO} shows the ISCO of the Schwarzschild-BR black hole in the field of the growing $l=2$ Legendre mode, one of the regular configurations of Table~\ref{tab:almostregular}, which is even about the equatorial plane. Since $\phi_{\rm eq}$ depends on $\omega$ only through $\hat\alpha$, so does $r_{\rm ISCO}$. For $\hat\alpha>0$, where $\phi_{\rm eq}$ decreases outward, the ISCO moves inward. The shift is large even for small $\hat\alpha$, since the growing mode is of order $\hat\alpha r^2/m^2$ at the ISCO, and it is reduced by the BR field. For $\hat\alpha<0$ the ISCO moves outward, increasingly rapidly, and for $B=0$, it ceases to exist at $\hat\alpha\lesssim -4\times10^{-4}$, where it has reached $r\simeq 7.2 m$. In GR, by contrast, $r_{\rm ISCO}$ equals the seed value for every scalar configuration.

\section{Conclusions}
In this paper we have presented exact solutions of GR with a free scalar field in the presence of a KNBR type black hole, and corresponding solutions giving KNBR type black hole in BD theory. In GR solutions, the scalar field is exact, not a small perturbation. We see that the scalar field decouples from some of the field equations by a particular choice, thanks to the method by Eriş and Gürses, and satisfies a weighted Laplace equation. The metric variables are chosen such that the decoupled equations are automatically satisfied by a GR seed solution, and remaining metric function  reduces to quadratures. Using KNBR solution as a seed, we obtain the scalar field and auxiliary metric function to have full solution of the Einstein-Maxwell-Scalar theory in different families: Weyl multipoles, Legendre modes and rod and line type solutions, as they are presented in Table \ref{tab:EMSKNBR}. In general, the solutions are singular at their sources.

We see that some of the scalar field configurations preserve the regularity of the horizon and can describe KNBR black holes living in external scalar fields, whose sources lie outside  the horizon or at infinity. In those cases we have a charged, rotating black hole living in both an external electromagnetic field of BR type and an external scalar field. The scalar field does not change horizon geometry and black hole variables, since the auxiliary function vanishes there. Hence the scalar field  only affects the variables and region external to the black hole. Some other physical properties and geodesic motion around these black holes and other solutions we have obtained were also briefly  discussed. Especially, the Petrov type  changes from $D$ to $I$, and the hidden symmetry of the seed  due to conformal to Carter structure, and hence separability of null geodesics, is lost.

Since the field equations of GR with a free scalar field and of Einstein frame BD theory are identical, the solutions we already obtained for GR are also solutions of that theory. In Jordan frame, a conformal transformation is  required to bring solutions to that frame.  We see that, the scalar field solutions giving rise to black holes in GR also give black holes in BD theory. Hence we have obtained  KNBR black holes in BD theory, together with solutions  that are singular on the horizon or on the axis. We investigated their properties briefly and see that most of them share the seed's properties. One important observation is that in Jordan frame,  horizon geometry of the black hole is distorted by the scalar field, whereas in Einstein frame it is not. Another difference from GR solutions is that geodesics of massive particles are modified by the BD scalar hence circular geodesics and ISCO are modified whereas in GR-scalar case they equal those of the seed.

The existence of such black holes does not contradict the no-hair theorems or Hawking's  theorem, since the spacetimes are not asymptotically flat and the scalar field either has sources outside  the horizon or is unbounded at infinity. Consistently with these theorems, the black holes themselves carry no scalar charge.  

Our analysis in this paper can be generalized to other non-aligned type D seeds in both GR and BD theories. The stability of the solutions \cite{Cardoso:2013fwa} or replacing the scalar sources with interior matter distributions \cite{EstevezDelgadoZannias,Park2016}
could be other directions we may pursue in the following works. 

\appendix

\section{BD Field Equations}
\subsection{Brans-Dicke-Maxwell Field Equations \label{AppendixIa}}
Here we present field equations of the Brans-Dicke theory for the line element (\ref{Stationarymetric}) and Maxwell field (\ref{vecpot}) in the Jordan frame.  The operators $\nabla$, $\dv$\, and $\Delta$
are flat two-dimensional operators in $(\rho,z)$, so $\dv(f\nabla g)=(fg_{,\rho})_{,\rho}+(fg_{,z})_{,z}\,$, $\Delta\equiv\partial_\rho^2+\partial_z^2$, and $\bar\nabla\equiv(-\partial_z,\partial_\rho)$, so that $\dv\bar\nabla f=0$. We write
$\mathbf V=(V_\rho,V_z)\equiv\nabla A_3-A\nabla A_0$. 

We use the Ricci form of the BD field equations
\begin{equation}\label{BDeq}
  R_{\mu\nu}= \frac{T_{\mu\nu}}{\phi}+\frac{\omega}{\phi^2}\phi_{;\mu}\phi_{;\nu}
+\frac{1}{\phi}\phi_{;\mu\nu}+\frac{1}{2\phi}g_{\mu\nu}\Box\phi,
\end{equation}
together with the scalar equation, (\ref{scalareq}) 
\begin{equation}\label{scalareq}
   \Box\phi=\frac{T}{2\omega+3}=0, 
\end{equation}
since the Maxwell energy-momentum tensor (\ref{TFmunu}) is traceless, i.  e. $T=T^{\mu}_{\phantom{\mu}\mu}=0$, 
 and Maxwell equations,  
 \begin{equation}\label{Maxwelleq}
  \nabla_\mu F^{\mu\nu}=0.  
 \end{equation}
 satisfying $F=dA$. 

The scalar equation  gives
\begin{equation}\label{scalarWnablaphi}
\dv\left(W\nabla\phi\right)=0,
\end{equation}
The two nontrivial Maxwell equations  for $\nu=t$ and  $\nu= \tilde\phi$
give
  \begin{align}\label{EqM1}
&\dv\left(\frac{e^{2U}}{W}\,\mathbf V\right)=0,\\
&\dv\left(We^{-2U}\nabla A_0 +\frac{A e^{2U}}{W}\, \mathbf V\right)
=0 .\label{EqM2}
\end{align}  
The remaining BD equations (\ref{BDeq}) reduce, after some algebra as:
\begin{eqnarray}\label{EqU}
&& \dv\left(W\phi\nabla U\right)+
\frac{\phi e^{4U}}{2W}|\nabla A|^2-W e^{-2U}|\nabla A_0|^2-\frac{e^{2U}}{W}|\mathbf V|^2=0, \qquad \\ 
&& \dv\left(\frac{\phi e^{4U}}{W}\nabla A\right)-\frac{4e^{2U}}{W}\,\nabla A_0\cdot\mathbf V=0, \label{EqA}\\
&&\phi\Big[2\left(W_{,\rho}K_{,\rho}-W_{,z}K_{,z}\right)-\left(W_{,\rho\rho}-W_{,zz}\right)-2W\left(U_{,\rho}^2-U_{,z}^2\right)\Big]\nonumber\\
&&+W\Big[2\left(K_{,\rho}\phi_{,\rho}-K_{,z}\phi_{,z}\right)-2\left(U_{,\rho}\phi_{,\rho}-U_{,z}\phi_{,z}\right)-\left(\phi_{,\rho\rho}-\phi_{,zz}\right)\Big]
-\frac{\omega W}{\phi}\left(\phi_{,\rho}^2-\phi_{,z}^2\right)\nonumber\\
&&+\frac{\phi e^{4U}}{2W}\left(A_{,\rho}^2-A_{,z}^2\right)+2We^{-2U}\left(A_{0,\rho}^2-A_{0,z}^2\right)-\frac{2e^{2U}}{W}\left(V_\rho^2-V_z^2\right)=0,\label{eqK1}\\[4pt]
&&\phi\Big[W_{,z}K_{,\rho}+W_{,\rho}K_{,z}-W_{,\rho z}-2WU_{,\rho}U_{,z}\Big]-\frac{\omega W}{\phi}\,\phi_{,\rho}\phi_{,z} \nonumber\\
&&+W\Big[K_{,\rho}\phi_{,z}+K_{,z}\phi_{,\rho}-U_{,\rho}\phi_{,z}-U_{,z}\phi_{,\rho}-\phi_{,\rho z}\Big]\nonumber \\
&&
+\frac{\phi e^{4U}}{2W}A_{,\rho}A_{,z}+2We^{-2U}A_{0,\rho}A_{0,z}-\frac{2e^{2U}}{W}V_\rho V_z=0,\label{eqK2}\\ 
&& \dv(\phi \nabla W)=0. \label{PhinablaW}
\end{eqnarray}
A crucial observation is that  using scalar equation (\ref{scalarWnablaphi}) and  (\ref{PhinablaW}) we see that 
\begin{equation}\label{scalarWphi}
 \Delta{\left(W\phi\right)}=0,   
\end{equation}
so the product $W\phi$ is harmonic.

The last equation 
\begin{eqnarray}
\Delta K&=&-|\nabla U|^2-\frac{\nabla\phi\cdot\nabla U}{\phi}+\frac{\nabla W\cdot\nabla\phi}{\phi W}-\frac{\omega}{2}\frac{|\nabla\phi|^2}{\phi^2}
\ -\frac{e^{4U}}{4W^2}|\nabla A|^2+\frac{e^{-2U}}{\phi}|\nabla A_0|^2+\frac{e^{2U}}{\phi W^2}|\mathbf V|^2, 
\end{eqnarray}
is not independent but follows from Bianchi identity, once the other equations hold. It is  nevertheless  useful for determining $K$, up to a harmonic function.

\subsection{Reduction to an Ernst system\label{AppendixIb}}

The magnetic and twist potentials $\mathcal{B}$ and $\chi$ are defined by
\begin{equation}\label{ErnstBtwits}
\bar\nabla \mathcal{B}=\frac{e^{2U}}{W}\,\mathbf V,\qquad
\bar\nabla\chi=\frac{\phi e^{4U}}{W}\nabla A-2\left(A_0\bar\nabla \mathcal{B}-\mathcal{B}\,\bar\nabla A_0\right),
\end{equation}
whose integrability conditions are (\ref{EqM1}) and (\ref{EqA}), respectively. 
   
With the definitions,
\begin{equation}\label{Ernstdef}
\Psi\equiv A_0+i\mathcal{B},\qquad \mathcal E\equiv \phi e^{2U}-|\Psi|^2+i\chi,\qquad \text{so that}\quad \mathrm{Re}\,\mathcal E+|\Psi|^2=\phi e^{2U},
\end{equation}
we find  an Ernst like system 
\begin{align} \label{ErnstBD}
\phi e^{2U}\,\dv \left(W\phi\,\nabla\mathcal E\right)&=W\phi\left(\nabla\mathcal E+2\Psi^*\nabla\Psi\right)\cdot\nabla\mathcal E,\\
\phi e^{2U}\,\dv \left(W\phi\,\nabla\Psi\right)&=W\phi\left(\nabla\mathcal E+2\Psi^*\nabla\Psi\right)\cdot\nabla\Psi,\nonumber
\end{align}
whose real and imaginary parts give linear combinations of the equations (\ref{scalarWnablaphi},\ref{EqM1},\ref{EqM2},\ref{EqU},\ref{EqA},\ref{scalarWphi}). 
These equations will be basis for the proof given in Section \ref{EGmethodBJBD}.


\end{document}